\pdfoutput=1
\documentclass[11pt,a4paper]{article}

\usepackage[T1]{fontenc}
\usepackage[utf8]{inputenc}
\usepackage{lmodern}
\usepackage{microtype}
\usepackage[margin=23mm]{geometry}
\usepackage{amsmath,amssymb,mathtools}
\usepackage{booktabs,longtable,tabularx,array}
\usepackage{pdflscape}
\usepackage{graphicx}
\usepackage{xcolor}
\usepackage[numbers,sort&compress]{natbib}
\usepackage[colorlinks=true,linkcolor=navy,citecolor=navy,urlcolor=navy]{hyperref}

\definecolor{navy}{HTML}{1B365D}
\graphicspath{{figures/}}
\title{%
  \textbf{\Large A Two-Component Cell-Dynamics Model of Radiation-Induced Germline Mutations:}\\[5pt]
  \textbf{\large Reinterpreting the Dose-Rate Effect, Quantitative Consistency with Coding-Genome Architecture, and Correspondence with Microscopic Initial Lesions}%
}

\author{%
  Yuichiro Manabe$^{1,*}$, \quad Yuka Ando$^{2}$, \quad Yoko Akiyama$^{1}$, \quad Fuminobu Sato$^{1}$\\[6pt]
  {\small $^{1}$Division of Sustainable Energy and Environmental Engineering, Graduate School of Engineering,}\\
  {\small The University of Osaka, 2-1 Yamadaoka, Suita, Osaka 565-0871, Japan}\\[2pt]
  {\small $^{2}$Department of Sustainable Energy and Environmental Engineering, School of Engineering,}\\
  {\small The University of Osaka, 2-1 Yamadaoka, Suita, Osaka 565-0871, Japan}\\[3pt]
  {\small $^{*}$Corresponding author: \texttt{manabe\_y@see.eng.osaka-u.ac.jp}}%
}

\date{December 28, 2026}

\begin{document}
\maketitle

\begin{abstract}
\noindent We present a unified theoretical working hypothesis that integrates the operational two-class biological separation of mouse specific-locus mutations reported by Russell and Hunsicker (2012)~\cite{russellHunsicker2012b}---comprising ``other lesions'' (OL; predominantly intragenic point mutations and small deletions/indels) and ``large lesions'' (LL+dy; multi-locus or homozygous-lethal large deletions and early-dying/sterile mutants)---into the Low-Dose (LD) / Whack-A-Mole (WAM) stem-cell dynamics framework~\cite{manabeBando2013,manabeWada2015wam}. Starting from coupled transition equations for normal and mutant spermatogonial stem cells, we derive the fundamental frequency differential equation $dF/dt = A(1-F) - BF$ and analyze the dose--dose-rate responses, spontaneous age accumulation, coding-genome scale consistency, split-dose augmentation, and whole-genome sequencing (WGS) predictions across the entire 16-condition Mega-mouse dataset ($1{,}920{,}174$ offspring in total)~\cite{russellKelly1982,russellHunsicker2012b}.

First, assuming neutral stem-cell retention for OL mutants ($B_{\mathrm{OL}} = 0$, implying zero effective mean decay $\lambda_{\mathrm{OL}} = 0$ under expectation-preserving stochastic clonal turnover), the reduced radiation-response equation yields a saturating function of cumulative dose alone with strictly no dose-rate dependence ($\mathrm{DREF} = 1.0$). Treating the non-irradiated control OL frequency ($2.04 \times 10^{-5}$) as linear accumulation up to an assumed mating age ($150\text{--}270$~days) places an upper bound on the endogenous point-mutation-equivalent dose rate of $r_{\mathrm{eff,OL}} \lesssim 1.61\text{--}2.89$~mGy/day (corresponding to a visible loss-of-function rate of $1.43 \times 10^{-9}$ per haploid coding bp per generation), consistent in order of magnitude with direct germline WGS spontaneous rates. Furthermore, the six-parameter common-denominator Poisson quasi-maximum-likelihood estimate (Poisson quasi-MLE) of the OL saturation parameter ($F_{\mathrm{OL,max}} = 20.07 \times 10^{-5}$; though its upper 95\% profile-likelihood bound remains open and indistinguishable from linear induction with weak lethal selection on the 15 OL points alone, $\Delta\mathrm{AIC} = 0.09$) lies within $98.2\%$ of the independent coding-sequence (CDS) reference scale corresponding to an average of one recoverable loss-of-function mutation per diploid stem-cell coding genome ($20.43 \times 10^{-5}$). Second, the LL+dy component is governed by an intra-track one-track two-DSB floor ($\beta_{\mathrm{low}}$), two-stage molecular DSB-repair competition between independent tracks ($r_{50} = 0.0588$~Gy/min $= 3.53$~Gy/h), and spermatogonial stem-cell survival selection $\exp(-\gamma D)$ ($\gamma = 0.174~\mathrm{Gy}^{-1}$), generating a dose-rate-dependent humped dose response. Under the nominal $1~\mathrm{R} = 0.01$~Gy convention, normalizing the initial OL slope to standard low-LET single-strand break yields ($\sim 1{,}000$~SSB/Gy) defines an effective mutation-conversion fraction of $\varepsilon_{\mathrm{misrepair}} \approx 1.87\%$ ($2.15\%$ under $1~\mathrm{R} = 0.87$~cGy), while a 1-Gy reference-scale unordered-pair DSB coincidence estimate across a representative 4-Mb deletion-tolerant window ($1.93 \times 10^{-4}~\mathrm{Gy}^{-1}$ at $30$~DSB/Gy) agrees within a factor of $1.03$ with the two-track excess slope $\beta_{\mathrm{high}} - \beta_{\mathrm{low}} = 1.99 \times 10^{-4}~\mathrm{Gy}^{-1}$.

Third, fitted across all 15 irradiated conditions ($N = 30$ OL and LL+dy points spanning $6.15$ decades of dose rate, $7 \times 10^{-6}$ to $10$~Gy/min) using exact common offspring denominators, the model reproduces the dataset without overdispersion (Poisson deviance $\mathrm{Dev}/\nu = 1.00$, $\chi^2/\nu = 1.29$, $\nu = 24$, with $21/30$ points within $\pm 1~\mathrm{SE}$), outperforming both the one-component WAM ODE model ($\Delta\mathrm{AIC} = +57.8$) and the fairest flexible one-component constant-ratio hump models sharing exact control baselines ($\Delta\mathrm{AIC} = +12.1\text{--}+14.0$, $\Delta\mathrm{BIC} = +10.7\text{--}+12.6$). In an out-of-fit consistency test against the $>15$-week fractionated $600~\mathrm{R} + 400~\mathrm{R}$ protocol ($0.90$~Gy/min), the zero-extra-parameter prediction under full niche reset ($150.1 \times 10^{-5}$ on an all-mutation basis) agrees within $-0.83~\mathrm{SE}$ of the observed $203.9 \pm 64.5 \times 10^{-5}$~\cite{russell1962,searle1974}. Moreover, separating OL and LL resolves why earlier unseparated WAM analyses yielded an apparent $41.7$-day ($7.1$~mGy/h) outlier, showing that mouse germline LL merges directly into the universal $0.5\text{--}4.3$~Gy/h eukaryotic chromosome-arm DSB-repair cluster. Overall, this framework reinterprets the historical ``$\mathrm{DREF} \approx 3$'' as a composite mixture of a dose-rate-independent OL component ($\mathrm{DREF} = 1.0$) and a strongly dose-rate-dependent LL component (induction slope ratio $4.01$, 95\% CI $[2.85, 5.75]$), and yields a falsifiable prediction for F1 germline WGS experiments varying dose rate at fixed total dose: an acute-to-chronic ratio near $1.0$ for point-mutation/small-indel classes versus $\approx 3.7\text{--}3.9$ for large structural deletions.

\end{abstract}


\section{Introduction}\label{sec:intro}

\subsection{The Mega-Mouse Project and Historical Interpretations of ``\texorpdfstring{$\mathrm{DREF} \approx 3$}{DREF approx 3}''}

In quantifying the hereditary risks of ionizing radiation in mammals, the ``Mega-mouse'' specific-locus test (SLT) project conducted at Oak Ridge National Laboratory (ORNL)~\cite{russellKelly1982,russellHunsicker2012b} remains the largest foundational experimental dataset in radiation genetics. Across the unfractionated stem-cell spermatogonia series alone, more than $840{,}000$ irradiated progeny ($840{,}972$ offspring across 15 irradiated groups in Table~2 of~\cite{russellHunsicker2012b}; stated as $840{,}930$ in the original text) and $1{,}079{,}202$ non-irradiated control progeny---totaling $1{,}920{,}174$ F1 mice---were scored for visible mutations at seven recessive marker loci (\textit{a}, \textit{b}, \textit{c}, \textit{d}, \textit{p}, \textit{se}, and \textit{s}).

A landmark discovery of these experiments was the ``dose-rate effect'' in adult male mouse spermatogonial stem cells: protracted exposures ($\le 0.8$~R/min) reduced induced mutation frequencies to roughly one-third of those produced by acute exposures ($\ge 24$~R/min) at the same total dose. First reported in 1958~\cite{russellKelly1958} and synthesized in classic reviews by Searle and the ORNL group~\cite{searle1974,russellKelly1982}, this phenomenon was historically interpreted through hypotheses of saturable or radiation-damaged DNA repair systems at high dose rates~\cite{goodhead1985,russellHunsicker2012b}. In international radiological protection, an empirical reduction factor of $\mathrm{DREF} \approx 3$ has long been referenced: ICRP Publication~103 (Annex~A, paragraph~A213)~\cite{icrp2007} cites a dose-rate reduction factor of typically $3\text{--}4$ (historically $3$) in the doubling-dose method ($\mathrm{DD} = 1$~Gy) for hereditary risk assessment alongside UNSCEAR syntheses~\cite{unscear2000,unscear2001} (distinct from the nominal $\mathrm{DDREF} = 2$ used by ICRP~103 for solid-cancer risk extrapolation).

\subsection{The Low-Dose / WAM Framework of Manabe and Bando (2013) and Limits of the Single-Population Approximation}

To formulate the Mega-mouse dose--dose-rate relationship dynamically, Manabe and Bando~\cite{manabeBando2013} introduced the Low-Dose (LD) stem-cell kinetics model incorporating DNA damage induction, self-renewal, spontaneous apoptosis, repair, and high-dose lethal selection. Calibrating three dynamical coefficients against a 13-condition subset compiled in Russell and Kelly (1982)~\cite{russellKelly1982} (comprising nine points with explicit error bars and four pooled/unbarred conditions) starting from the control baseline $F(0)$, they demonstrated that a single differential equation could broadly capture the transition from chronic to acute exposures. This reaction-rate formulation subsequently evolved into the Whack-A-Mole (WAM) model applied across animal and plant mutagenesis and DDREF re-evaluations~\cite{manabeNakamura2014,manabeWada2015wam,wada2016,bando2019}, as well as the SeeSaw extension addressing clinical high-dose regimes beyond the linear-quadratic model~\cite{bando2021}.

Nevertheless, treating all specific-locus mutations as a single homogeneous population exhibited structural limitations. In particular, a single pooled equation could not simultaneously reconcile the pronounced humped turnover observed under high-dose acute irradiation ($10$~Gy / $1{,}000$~R) and the persistent nonzero linear slope extending down to ultra-low dose rates ($0.0007$~R/min) in a manner grounded in the distinct molecular natures of radiation-induced lesions.

\subsection{Biological Separation of Mutation Classes by Russell and Hunsicker (2012)}

A decisive biological clue resolving this limitation emerged from the retrospective complementation-group and molecular reanalysis of archived ORNL mutant stocks by Russell and Hunsicker (2012)~\cite{russellHunsicker2012b}. Re-examining decades of genetic and molecular data, they operationally partitioned what had historically been pooled as ``seven-locus mutations'' into two distinct lesion categories, based on homozygous viability, multi-locus involvement, and proportional within-locus/condition allocation of untested postnatally lost mutants ($\mathrm{NT(dl)}$) (accordingly, the ``classified'' counts $\mathrm{OL} + \mathrm{LL{+}dy}$ analyzed below include genetically tested mutants together with early-dying/sterile $\mathrm{dy}$ mutants assigned to LL and proportionally allocated $\mathrm{NT(dl)}$ counts):
\begin{enumerate}
  \item \textbf{Other Lesions (OL component):} Homozygous-viable or strictly intragenic single-locus phenotypes dominated by base substitutions, frameshifts, and small intragenic deletions/indels (modeled here as arising predominantly via single-track one-hit conversion, while noting the original authors' caveat that low-dose curvature itself cannot be excluded empirically).
  \item \textbf{Large Lesions (LL component; denoted LL+dy including the $\mathrm{dy}$ group):} Multi-locus deletions, homozygous-lethal chromosomal deletions/rearrangements, and correlated early-dying or sterile ($\mathrm{dy}$) mutants, modeled here as arising from both intra-track two-DSB events (one-track baseline) and time-dependent pairwise interaction of independent tracks (two-track pathway).
\end{enumerate}

The central empirical finding of Russell and Hunsicker (2012)~\cite{russellHunsicker2012b} is that \textbf{the dose-rate effect is restricted entirely to the LL+dy class} (whose $0\text{--}600$~R acute-to-chronic slope ratio exceeds $3.4$), whereas the per-dose yield of the OL component exhibits no discernible dose-rate dependence across the entire $6.15$-decade span of the 15 irradiated conditions analyzed here ($7 \times 10^{-6}$ to $10$~Gy/min; referred to in the original abstract as ``more than seven orders of magnitude''). Historically, in 1982 the ORNL group had concluded that the dose-rate effect did not stem from a qualitative shift between two-track and one-track events~\cite{russellKelly1982a}; their own reversal of that conclusion 30 years later underscores that the OL/LL partition reflects an authentic biological distinction rather than post-hoc data splitting.

\subsection{Objectives and Organization of This Paper}

The objective of this study is not to claim discovery of the OL/LL dichotomy itself, but rather to integrate the known Russell--Hunsicker two-class biological classification~\cite{russellHunsicker2012b} into a quantitative stem-cell dynamics differential-equation framework~\cite{manabeBando2013,manabeWada2015wam} that coherently accounts for dose--dose-rate responses, spontaneous age accumulation, coding-genome scale consistency, out-of-fit split-dose augmentation, multiscale chromosome-arm target hierarchy, and falsifiable F1 whole-genome sequencing (WGS) predictions, while explicitly delineating statistical uncertainties and model limitations. We emphasize throughout that this mathematical framework represents a working hypothesis whose quantitative consistency with existing SLT data does not by itself prove a unique microscopic mechanism.

The remainder of this paper is organized as follows. Section~\ref{sec:theory} derives the governing mutation-frequency equation from coupled normal/mutant stem-cell ODEs, formulates OL dose-rate independence, spontaneous age accumulation, two-stage LL DSB-repair kinetics coupled with survival selection, and order-of-magnitude correspondence with initial SSB/DSB yields. Section~\ref{sec:cds} evaluates the coding-sequence (CDS) architecture of the seven SLT target loci on the GRCm39 reference assembly and examines its independent quantitative consistency with the fitted OL saturation scale. Sections~\ref{sec:params} and~\ref{sec:validation} present common-denominator six-parameter Poisson quasi-MLE estimation, fair AIC/BIC comparisons against flexible one-component competitors, and condition-by-condition residual and profile-likelihood diagnostics across all 16 experimental groups. Section~\ref{sec:discussion} discusses the biophysical reinterpretation of DREF, locus-specific deletion tolerance, out-of-fit split-dose consistency checks, comparisons with somatic and germline WGS studies, unification with the multiscale space--time hierarchy and chromosome-arm target scaling of dynamic multi-target recovery theory~\cite{shibata2026dynamic,manabe2026scaling}, and structural limitations (including $\gamma$-ray versus X-ray radiation-quality confounding and spontaneous mosaic clusters). Section~\ref{sec:conclusion} summarizes our conclusions.

\section{Formulation of the Theoretical Model}\label{sec:theory}

\subsection{Derivation from Coupled Dynamics of Normal (\texorpdfstring{$N_n$}{Nn}) and Mutant (\texorpdfstring{$N_m$}{Nm}) Stem Cells}

We partition the effective spermatogonial stem-cell pool in the adult mouse testis into normal stem cells $N_n(t)$ and mutant stem cells $N_m(t)$ carrying a recoverable mutation at one of the seven SLT marker loci (in vivo, homeostatic $\mathrm{GFR}\alpha 1^{+}$ stem-cell maintenance involves continual interconversion between singly isolated $A_{\mathrm{s}}$ cells and syncytial cysts~\cite{hara2014}; here $N(t) = N_n(t) + N_m(t)$ coarse-grains the effective germline-transmitting stem-cell pool). Following the Low-Dose (LD) and reaction-rate WAM formulations~\cite{manabeBando2013,manabeNakamura2014,manabeWada2015wam}, we define the elementary transition rates:
\begin{itemize}
  \item $\beta_n$: net self-renewal proliferation rate of normal stem cells;
  \item $\beta_m$: net self-renewal proliferation rate of mutant stem cells;
  \item $T_{mn}$: forward mutation / lesion-fixation transition rate from normal to mutant cells ($n \to m$);
  \item $T_{nm}$: effective repair / reversion rate from damaged/mutant state back to normal ($m \to n$);
  \item $d_n$: elimination rate of normal cells via spontaneous apoptosis and radiation killing;
  \item $d_m$: elimination rate of mutant cells via spontaneous apoptosis and radiation killing.
\end{itemize}
The coupled ordinary differential equation (ODE) system governing $N_n(t)$ and $N_m(t)$ is
\begin{equation}\label{eq:system}
\left\{
\begin{aligned}
\frac{dN_{n}(t)}{dt} &= \bigl(\beta_{n} - d_{n} - T_{mn}\bigr)\,N_{n}(t) + T_{nm}\,N_{m}(t),\\
\frac{dN_{m}(t)}{dt} &= T_{mn}\,N_{n}(t) + \bigl(\beta_{m} - d_{m} - T_{nm}\bigr)\,N_{m}(t).
\end{aligned}
\right.
\end{equation}
Defining the mutant stem-cell fraction $F(t) \equiv N_m(t)/N(t)$ (identified on the same per-allele/offspring phenotypic scale for post-recovery matings $\ge 7$~weeks post-exposure) and applying the quotient rule gives
\begin{equation}\label{eq:quotient}
\frac{dF}{dt} = \frac{d}{dt}\!\left(\frac{N_{m}}{N}\right)
= \frac{1}{N}\frac{dN_{m}}{dt} - \frac{N_{m}}{N^{2}}\frac{dN}{dt}
= \frac{1}{N}\left(\frac{dN_{m}}{dt} - F\,\frac{dN}{dt}\right).
\end{equation}

In the homeostatic adult mammalian spermatogonial stem-cell pool (under steady maintenance or following niche repopulation), two conditions apply:
\begin{itemize}
  \item \textbf{Tissue homeostasis (stationary total pool):} The stem-cell niche operates at carrying capacity so that $dN/dt \approx 0$ in homeostasis and after post-irradiation repopulation. Because acute high-dose irradiation transiently depletes the surviving stem-cell denominator \emph{during} exposure, Section~\ref{subsec:ll-dyn} explicitly derives the high-dose survival-selection factor from a two-subpopulation surviving-denominator system rather than assuming $dN/dt = 0$ during acute killing.
  \item \textbf{Rare-mutant regime:} Across all SLT conditions (Table~\ref{tab:conditions}), $F$ lies between $10^{-5}$ and $7.6 \times 10^{-4}$, so $N_m \ll N_n \approx N$ and $1 - F \approx 1$.
\end{itemize}
Substituting $dN/dt = 0$ into Eq.~\eqref{eq:quotient} gives
\begin{equation}\label{eq:substitution}
\frac{dF}{dt} = \frac{1}{N}\Bigl[T_{mn}N_{n} + \bigl(\beta_{m} - d_{m} - T_{nm}\bigr)N_{m}\Bigr],
\end{equation}
and inserting $N_n = N - N_m$ yields
\begin{equation}\label{eq:AB}
\frac{dF}{dt} = T_{mn}\!\left(\frac{N - N_{m}}{N}\right) - \bigl(T_{nm} + d_{m} - \beta_{m}\bigr)\!\left(\frac{N_{m}}{N}\right) = A\,(1-F) - B\,F,
\end{equation}
where $A \equiv T_{mn}$ is the effective mutation induction rate and $B \equiv T_{nm} + d_m - \beta_m$ is the net effective elimination rate of mutant stem cells. We thus obtain the fundamental mutation-frequency ODE:
\begin{equation}\label{eq:basic}
\frac{dF}{dt} = A\,(1-F) - B\,F.
\end{equation}

\subsection{Two-Component Decomposition and Endogenous Background Stimulus \texorpdfstring{$r_{\mathrm{eff}}$}{r\_eff}}

We decompose the total observed mutation frequency $F(t)$ along two orthogonal axes: (i) lesion class, separating $F(t)$ into the linear sum of OL and LL+dy components following Russell and Hunsicker (2012)~\cite{russellHunsicker2012b}, and (ii) origin, distinguishing non-irradiated spontaneous baseline frequencies $F_{X,\mathrm{control}}$ from radiation-induced increments $\Delta F_X$:
\begin{equation}\label{eq:decomp}
\begin{aligned}
F(t) &= \underbrace{F_{\mathrm{OL}}(t) + F_{\mathrm{LL}}(t)}_{\text{Lesion-class separation (Russell \& Hunsicker, 2012)}}\\[2pt]
&= \underbrace{\bigl[F_{\mathrm{OL,control}} + F_{\mathrm{LL,control}}\bigr]}_{\text{Spontaneous baseline (OL: age accumulation; LL: clearance balance, Sec.~\ref{subsec:ol-age})}}\\
&\quad +\; \underbrace{\bigl[\Delta F_{\mathrm{OL}}(D) + \Delta F_{\mathrm{LL}}(D,r)\bigr]}_{\text{Radiation-induced increment}\;\left(\Delta F_{X}\equiv F_{X}-F_{X,\mathrm{control}}\right)}.
\end{aligned}
\end{equation}

\begin{figure}[tbp]
\centering
\includegraphics[width=0.96\textwidth]{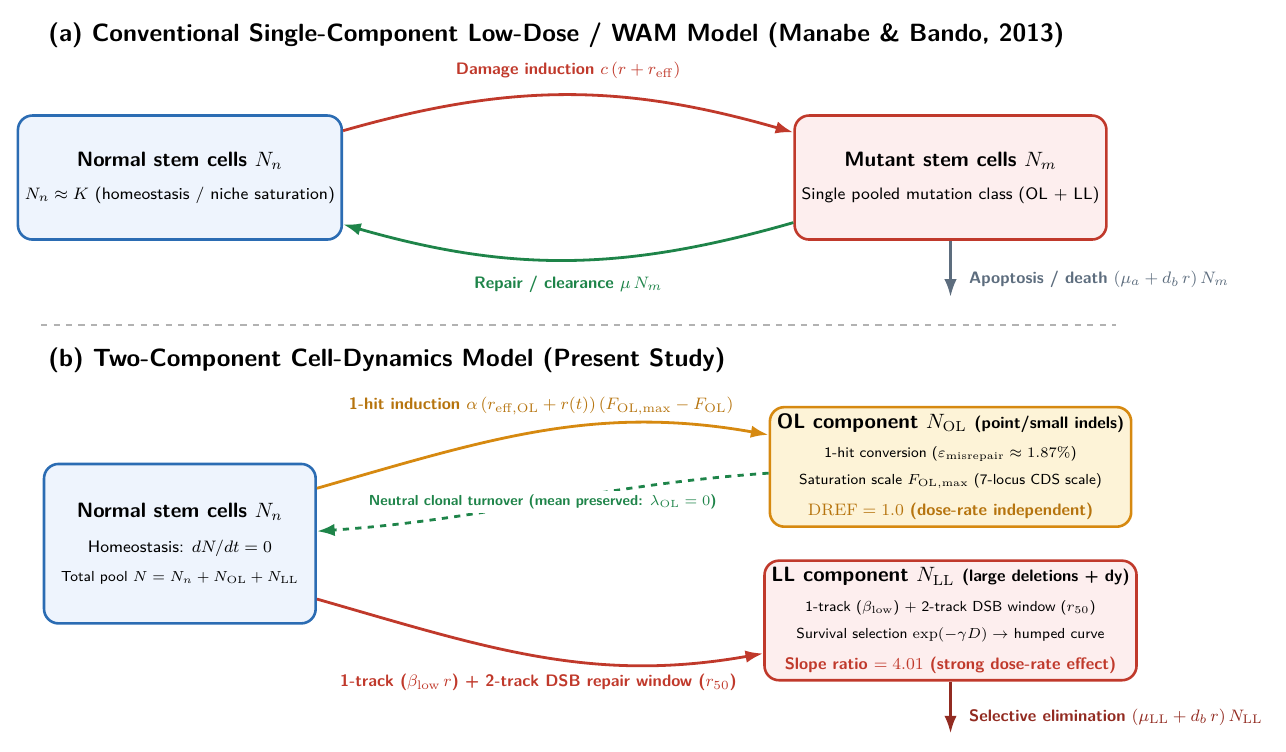}
\caption{Comparison of stem-cell state-transition architectures between (a) the conventional single-component Low-Dose / WAM model~\cite{manabeBando2013,manabeWada2015wam} and (b) the present two-component cell-dynamics model separating dose-rate-independent other lesions (OL; neutral clonal retention $\lambda_{\mathrm{OL}} = 0$, $\mathrm{DREF} = 1.0$) from dose-rate-dependent large lesions (LL+dy; intra-track one-track floor $\beta_{\mathrm{low}}$, two-track DSB-repair window $r_{50}$, and stem-cell survival selection $\exp(-\gamma D)$).\label{fig:scheme}}
\end{figure}

Figure~\ref{fig:scheme} contrasts the conventional single-population LD/WAM architecture with our two-component model. In statistical estimation (Section~\ref{sec:params}), total predicted frequencies $F_X = F_{X,\mathrm{control}} + \Delta F_X$ with fixed empirical control baselines $F_{X,\mathrm{control}}$ are confronted directly against the exact observed counts in each irradiated group.

To connect spontaneous and radiation-induced processes, we express endogenous DNA-damaging stresses (reactive oxygen species, thermal fluctuations, replication-associated breaks) as an equivalent low-LET dose rate $r_{\mathrm{eff}}$ (Gy/min). Crucially, however, isolated base lesions and simple single-strand breaks (SSBs) are repaired with extremely high fidelity using the complementary strand, whereas endogenous double-strand breaks (DSBs) arising during S-phase replication carry a much higher propensity for large deletions or lethality. Reflecting this repair-fidelity hierarchy, we distinguish the DSB-equivalent endogenous background rate $r_{\mathrm{eff,LL}} = 1.85 \times 10^{-5}$~Gy/min ($= 26.6$~mGy/day~\cite{manabeBando2013,bando2019}) from the fixed-point-mutation-equivalent endogenous rate $r_{\mathrm{eff,OL}}$ (whose upper bound is roughly an order of magnitude smaller, Section~\ref{subsec:ol-age}). Under artificial exposure at dose rate $r(t)$, the total stimulus rate for pathway $X \in \{\mathrm{OL}, \mathrm{LL}\}$ is $r_{\mathrm{eff},X} + r(t)$.

\subsection{Dynamics and Dose-Rate Independence of Other Lesions (OL Component)}\label{subsec:ol-indep}

Because OL mutations consist predominantly of localized intragenic changes without gross chromosomal disruption, we adopt as a working hypothesis that OL-bearing spermatogonial stem cells retain normal self-renewal ($\beta_m \approx \beta_n$) and apoptotic resistance ($d_m \approx d_n$) with negligible post-fixation reversion ($T_{nm} = 0$). Under homeostatic maintenance, net selective elimination vanishes ($B_{\mathrm{OL}} = T_{nm} + d_m - \beta_m = 0$), so OL mutants are neutrally retained in the stem-cell pool.

Setting $B = 0$ with a constant $A$ in Eq.~\eqref{eq:basic}, however, would imply asymptotic saturation at $F = 1$ ($100\%$), incompatible with the empirical SLT scale ($\sim 2 \times 10^{-4}$). We therefore introduce a phenomenological effective recoverable target capacity $F_{\mathrm{OL,max}}$ (i.e., $A_{\mathrm{OL}}(F) = \alpha [r_{\mathrm{eff,OL}} + r(t)](F_{\mathrm{OL,max}} - F)/(1 - F)$) together with a general effective decay constant $\lambda_{\mathrm{OL}}$ to be tested against data:
\begin{equation}\label{eq:ol-dyn}
\frac{dF_{\mathrm{OL}}}{dt} = \alpha\,\bigl(r_{\mathrm{eff,OL}} + r(t)\bigr)\,\bigl(F_{\mathrm{OL,max}} - F_{\mathrm{OL}}\bigr) - \lambda_{\mathrm{OL}}\,F_{\mathrm{OL}}.
\end{equation}

In the adult mouse testis, spermatogonial stem cells undergo continual stochastic, equipotent clonal turnover among neighboring stem cells~\cite{klein2010,hara2014,kitadate2019,nakagawa2021}. Under strictly neutral clonal replacement (Moran / voter-type dynamics), stochastic extinction of individual mutant clones is compensated exactly by clonal expansion of surviving mutant lineages, preserving the population expectation $\mathbb{E}[F_{\mathrm{OL}}]$ and yielding $\lambda_{\mathrm{OL}} = 0$ theoretically (tested empirically via profile likelihood in Section~\ref{subsec:ol-retention}). Indeed, observed OL frequencies at $3.00$~Gy remain flat across $7 \times 10^{-6}$ to $10$~Gy/min and accumulate without decay over $300\text{--}417$-day chronic exposures to $13\text{--}22 \times 10^{-5}$.

Taking the age-matched control frequency $F_{\mathrm{OL,control}}$ as baseline and neglecting additional endogenous OL accumulation during the irradiation window because $r_{\mathrm{eff,OL}} \lesssim 1.61\text{--}2.89$~mGy/day is small (strictly, differential background integration over duration $T$ introduces an attenuation factor $\exp(-\alpha r_{\mathrm{eff,OL}} T) \approx 0.74\text{--}0.85$ at $T = 417$~days in condition~\#5, whose statistical impact is evaluated directly in Section~\ref{subsec:ol-retention}), the reduced radiation-induction ODE reads
\begin{equation}\label{eq:ol-reduced}
\frac{dF_{\mathrm{OL}}}{dt} = \alpha\,r(t)\,\bigl(F_{\mathrm{OL,max}} - F_{\mathrm{OL}}\bigr), \qquad F_{\mathrm{OL}}(0) = F_{\mathrm{OL,control}}.
\end{equation}
Transforming the independent variable from time $t$ to accumulated dose $D$ via $d/dt = r(t)\,(d/dD)$ ($dD = r(t)\,dt$ for $r(t) > 0$) eliminates the dose rate $r(t)$ identically:
\begin{equation}\label{eq:ol-dose}
\frac{dF_{\mathrm{OL}}}{dD} = \alpha\,\bigl(F_{\mathrm{OL,max}} - F_{\mathrm{OL}}\bigr).
\end{equation}
Integrating Eq.~\eqref{eq:ol-dose} from $F_{\mathrm{OL}}(0) = F_{\mathrm{OL,control}}$ yields the exact dose-dependent saturation curve
\begin{equation}\label{eq:ol-solution}
F_{\mathrm{OL}}(D) = F_{\mathrm{OL,max}} - \bigl(F_{\mathrm{OL,max}} - F_{\mathrm{OL,control}}\bigr)\,e^{-\alpha D},
\end{equation}
which depends solely on cumulative dose $D$ and implies $\mathrm{DREF} = 1.0$ across all dose rates within the reduced approximation.

\subsection{Spontaneous Age Accumulation of OL and Upper Bound on \texorpdfstring{$r_{\mathrm{eff,OL}}$}{r\_eff,OL}}\label{subsec:ol-age}

Because neutral clonal turnover entails $\lambda_{\mathrm{OL}} = 0$ for the population mean, non-irradiated control OL frequency does not equilibrate on a multi-week timescale; rather, starting from any pre-pubertal developmental contribution $F_{\mathrm{OL,dev}} \ge 0$, it accumulates monotonically with paternal age $T_{\mathrm{age}}$:
\begin{equation}\label{eq:control-balance}
\begin{aligned}
F_{\mathrm{OL,control}}(T_{\mathrm{age}})
&= F_{\mathrm{OL,max}} - \bigl(F_{\mathrm{OL,max}} - F_{\mathrm{OL,dev}}\bigr)\,e^{-\alpha\,r_{\mathrm{eff,OL}}\,T_{\mathrm{age}}} \\
&\approx F_{\mathrm{OL,dev}} + \alpha\,r_{\mathrm{eff,OL}}\,F_{\mathrm{OL,max}}\,T_{\mathrm{age}}.
\end{aligned}
\end{equation}
This age-proportional accumulation is qualitatively consistent with direct germline WGS measurements demonstrating linear paternal-age accumulation of \textit{de novo} SNVs in mice~\cite{lindsay2019} and constant annual somatic SNV accumulation in mammalian intestinal crypts~\cite{cagan2022}. Because individual paternal ages for the historical ORNL control pool ($1{,}079{,}202$ offspring) were not tabulated in Russell and Hunsicker (2012) Table~2 and $F_{\mathrm{OL,dev}}$ cannot be separated from a single pooled control point, we adopt a representative adult mating-age range $T_{\mathrm{age}} = 150\text{--}270$~days ($\sim 5\text{--}9$~months~\cite{lindsay2019}). Evaluating the exact exponential form of Eq.~\eqref{eq:control-balance} at $F_{\mathrm{OL,dev}} \ge 0$ with $F_{\mathrm{OL,control}} = 2.04 \times 10^{-5}$, $\alpha = 0.247~\mathrm{Gy}^{-1}$, and $F_{\mathrm{OL,max}} = 20.07 \times 10^{-5}$ (Table~\ref{tab:params}) yields the upper bound
\begin{equation}\label{eq:control-solve}
\begin{aligned}
r_{\mathrm{eff,OL}} &\le -\frac{\ln\!\left(1 - F_{\mathrm{OL,control}}/F_{\mathrm{OL,max}}\right)}{\alpha\,T_{\mathrm{age}}} \approx 1.61\text{--}2.89~\mathrm{mGy/day} \\
&\quad \bigl(\text{linear approximation: } 1.52\text{--}2.74~\mathrm{mGy/day}\bigr).
\end{aligned}
\end{equation}
Thus $r_{\mathrm{eff,OL}} \lesssim 1.61\text{--}2.89$~mGy/day ($f \equiv r_{\mathrm{eff,OL}}/r_{\mathrm{eff,LL}} \lesssim 0.06\text{--}0.11$) lies roughly an order of magnitude below the DSB-equivalent endogenous stimulus $r_{\mathrm{eff,LL}} = 26.6$~mGy/day, reflecting the high repair fidelity of tens of thousands of daily endogenous base/SSB lesions (Section~\ref{subsec:micro}). At mating age, the dimensionless control occupancy of the OL saturation scale is $10.2\%$:
\begin{equation}\label{eq:control-ratio}
\rho_{\mathrm{OL,control}} \equiv \frac{F_{\mathrm{OL,control}}}{F_{\mathrm{OL,max}}} = \frac{2.04\times 10^{-5}}{20.07\times 10^{-5}} \approx 0.102 \qquad (10.2\%).
\end{equation}
(Note that the $<2$-week mean lifetime of individual spermatogonial clones~\cite{klein2010} measures stochastic lineage drift rather than decay of the population expectation $\mathbb{E}[F_{\mathrm{OL}}]$.)

\subsection{Two-Stage Recovery Kinetics and Survival Selection for Large Lesions (LL Component)}\label{subsec:ll-dyn}

We model large lesions (LL+dy) as arising from pairwise DSB interactions via two pathways: an \textbf{intra-track linear pathway} ($\beta_{\mathrm{1\text{-}track}}\,r(t)$, two proximal DSBs produced by a single radiation track) and an \textbf{inter-track two-hit pathway} ($k_{\mathrm{2\text{-}hit}}[r_{\mathrm{eff,LL}} + r(t)]^2$, interaction of two temporally independent tracks), balanced in a single-timescale reference skeleton by cellular elimination $\mu_{\mathrm{LL}}$ of deleterious large-deletion stem cells and radiation killing $d_b[r_{\mathrm{eff,LL}} + r(t)]$:
\begin{equation}\label{eq:ll-dyn}
\frac{dF_{\mathrm{LL}}}{dt} = \Bigl[\beta_{\mathrm{1\text{-}track}}\,r(t) + k_{\mathrm{2\text{-}hit}}\,\bigl(r_{\mathrm{eff,LL}} + r(t)\bigr)^{2}\Bigr]\bigl(1 - F_{\mathrm{LL}}\bigr) - \Bigl[\mu_{\mathrm{LL}} + d_{b}\,\bigl(r_{\mathrm{eff,LL}} + r(t)\bigr)\Bigr]\,F_{\mathrm{LL}}.
\end{equation}
Solving Eq.~\eqref{eq:ll-dyn} directly at constant $r$ under a single timescale and homogeneous population yields only monotonic approach to equilibrium, failing to reproduce either the rapid dose-rate transition or the humped turnover at $10$~Gy. Retaining the non-irradiated control balance ($k_{\mathrm{2\text{-}hit}}r_{\mathrm{eff,LL}}^2 = \mu_{\mathrm{LL}}F_{\mathrm{LL,control}}$) as the initial condition, we resolve the radiation response into two physically distinct dynamical tiers to derive Eqs.~\eqref{eq:beta-r} and~\eqref{eq:ll-response} explicitly.

The first tier is \textbf{molecular two-stage DSB-repair kinetics}. Whether two independent tracks interact to fix an irreversible large deletion before repair is governed not by multi-day cellular clearance $1/\mu_{\mathrm{LL}}$, but by rapid molecular DSB repair at rate $\mu_{\mathrm{DSB}}$ (minutes to tens of minutes) competing against inter-track arrival. Denoting by $p_1(t)$ the fraction of cells carrying a repairable first-stage lesion in the dilute regime ($p_0 \approx 1$, $p_1(0) = 0$), with first-lesion production rate $k_1 r$, molecular repair rate $\mu_{\mathrm{DSB}}$, second-stage fixation/depletion rate $k_2 r$, and dose-rate-independent baseline induction $\beta_{\mathrm{low}}\,r$ (predominantly $\beta_{\mathrm{1\text{-}track}}$), the coupled two-stage ODE system is
\[
\frac{dp_1}{dt} = k_1\,r - (\mu_{\mathrm{DSB}} + k_2\,r)\,p_1 \quad \bigl(p_1(0)=0\bigr),
\qquad
\frac{dM_{\mathrm{LL}}}{dt} = \beta_{\mathrm{low}}\,r + k_2\,r\,p_1.
\]
Exact integration at constant dose rate $r$ over duration $T = D/r$, with $r_{50} \equiv \mu_{\mathrm{DSB}}/k_2$ and $z \equiv (\mu_{\mathrm{DSB}}/r + k_2)D = k_2(r_{50}/r + 1)D$, yields
\[
M_{\mathrm{LL}}(D, r) = F_{\mathrm{LL,control}} + \left[\,\beta_{\mathrm{low}} + k_1\,\frac{r}{r + r_{50}}\left(1 - \frac{1 - e^{-z}}{z}\right)\,\right] D.
\]
This exact solution bridges two classical limits: for $k_2 \to 0$ at fixed $c_2 \equiv k_1 k_2/2$, it reduces identically to the Lea--Catcheside quadratic-time-factor law $c_2 D^2 G_2(\mu_{\mathrm{DSB}} T)$ with $G_2(x) = 2(x - 1 + e^{-x})/x^2$~\cite{leaCatcheside1942,catchesideLeaThoday1946b}; in the quasi-stationary regime $1 - (1 - e^{-z})/z \to 1$ ($z \gg 1$), identifying $\beta_{\mathrm{high}} - \beta_{\mathrm{low}} \equiv k_1$ and $r_{50} \equiv \mu_{\mathrm{DSB}}/k_2$ yields the Michaelis--Menten-type per-dose induction slope:
\begin{equation}\label{eq:beta-r}
\beta(r) = \beta_{\mathrm{low}} + \bigl(\beta_{\mathrm{high}} - \beta_{\mathrm{low}}\bigr)\,\frac{r}{r + r_{50}}.
\end{equation}

Notably, cross-collisions between artificial tracks and endogenous background $r_{\mathrm{eff,LL}} = 1.85 \times 10^{-5}$~Gy/min within the fast molecular window ($r_{50} = 0.0588$~Gy/min) contribute at most $2 r_{\mathrm{eff,LL}}/r_{50} \approx 6.3 \times 10^{-4}$, some $397$-fold smaller than the empirical ratio $\beta_{\mathrm{low}}/\beta_{\mathrm{high}} = 6.61/26.49 = 0.250$. Hence the chronic floor $\beta_{\mathrm{low}}$ ($\approx 25\%$ of $\beta_{\mathrm{high}}$) reflects intra-track single-track two-DSB events, whereas the $4.01$-fold rise across $r_{50} = 0.0588$~Gy/min ($3.53$~Gy/h) reflects inter-track two-DSB interaction competing with fast DSB repair. Across the 15 LL data points, the quasi-stationary form~\eqref{eq:beta-r} ($\mathrm{Dev}_{\mathrm{LL}} = 12.14$, $\chi^2_{\mathrm{LL}} = 11.97$) outperforms the $k_2 \to 0$ Lea--Catcheside limit ($\mathrm{Dev}_{\mathrm{LL}} = 21.39$, $\chi^2_{\mathrm{LL}} = 20.10$) by $\Delta\mathrm{Dev} = +9.25$, while finite-$k_2$ exact fits ($k_2 = 1.0, 3.0~\mathrm{Gy}^{-1}$) yield $\mathrm{Dev}_{\mathrm{LL}} = 13.27, 12.43$ (Appendix~\ref{app:stats} and Section~\ref{subsec:multiscale-hierarchy}). Because the quasi-stationary fit identifies the ratio $r_{50} = \mu_{\mathrm{DSB}}/k_2$ directly, converting $r_{50}$ to an absolute DSB-repair half-time $\ln 2/\mu_{\mathrm{DSB}} \approx 4\text{--}12$~min depends on $k_2 \sim 1\text{--}3~\mathrm{Gy}^{-1}$.

\begin{figure}[tbp]
\centering
\includegraphics[width=0.98\textwidth]{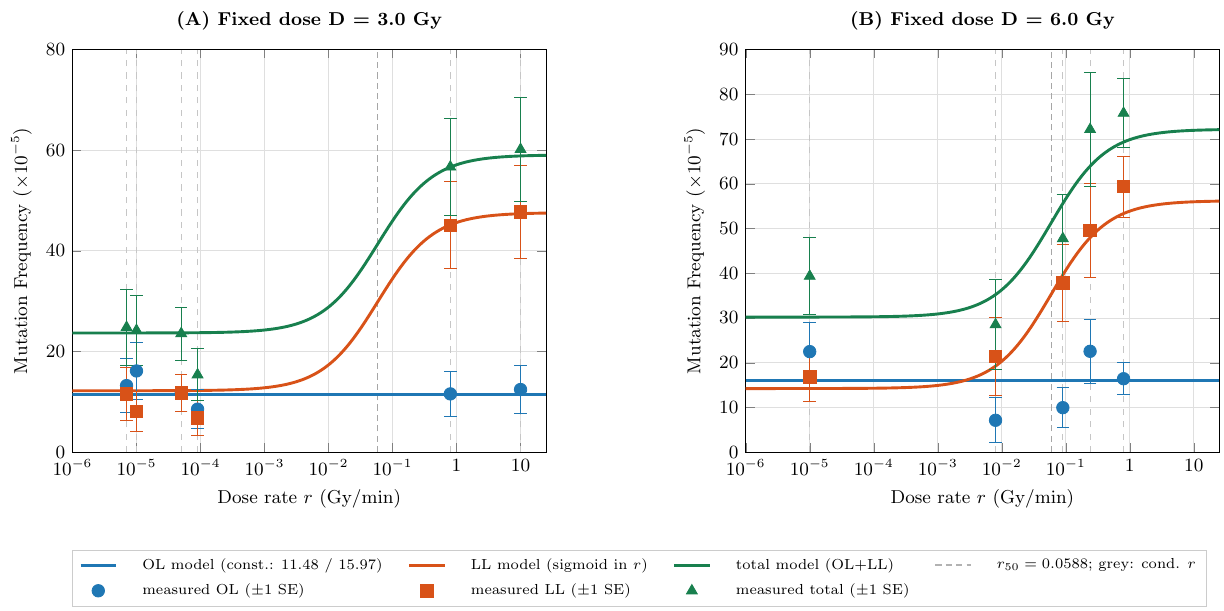}
\caption{Dose-rate response profiles at fixed absorbed doses of (A) $D = 3.0$~Gy and (B) $D = 6.0$~Gy across $10^{-6}$ to $10$~Gy/min (log scale), contrasting the horizontal dose-rate independence of OL ($\mathrm{DREF} = 1.0$) against the sigmoidal transition of LL+dy around $r_{50} = 0.0588$~Gy/min ($3.53$~Gy/h). Error bars denote Poisson $\pm 1~\mathrm{SE}$.\label{fig:doserate-profile}}
\end{figure}

The second tier is \textbf{population-level stem-cell survival selection}. Mammalian spermatogonial stem cells exhibit cell-cycle-linked heterogeneity in radiosensitivity~\cite{russell1962,searle1974}. Partitioning the surviving pool during exposure into a radiosensitive, mutation-competent subpopulation $S$ (initial fraction $w_S$, killing rate $\gamma_S$, LL induction slope $\beta_S(r)$) and a radioresistant pool $R$ (initial fraction $1 - w_S$, killing rate $\gamma_R < \gamma_S$, $\beta_R \ll \beta_S$):
\[
\frac{dN_S}{dD} = -\gamma_S N_S, \qquad
\frac{dN_{S,m}}{dD} = \beta_S(r)\,N_S - \gamma_S N_{S,m}, \qquad
\frac{dN_R}{dD} = -\gamma_R N_R,
\]
integrating to $N_S(D) = w_S N_0 e^{-\gamma_S D}$, $N_{S,m}(D) = w_S N_0 [F_{S,0} + \beta_S(r)D]e^{-\gamma_S D}$, and $N_R(D) = (1-w_S)N_0 e^{-\gamma_R D}$, and dividing by the surviving denominator $N_S(D) + N_R(D) = N_0 e^{-\gamma_R D}[1 - w_S(1 - e^{-\gamma D})]$ with excess differential killing coefficient $\gamma \equiv \gamma_S - \gamma_R > 0$ yields at leading order in $w_S \ll 1$ (with $F_{\mathrm{LL,control}} \equiv w_S F_{S,0}$ and $\beta(r) \equiv w_S \beta_S(r)$) the humped LL dose--dose-rate response:
\begin{equation}\label{eq:ll-response}
F_{\mathrm{LL}}(D, r) = \bigl[F_{\mathrm{LL,control}} + \beta(r)\,D\bigr]\,e^{-\gamma D}.
\end{equation}
That $\exp(-\gamma D)$ captures population-level survival selection rather than an arbitrary empirical damping factor is independently tested against $>15$-week split-dose repopulation data in Section~\ref{subsec:split-dose} (the overall dose-rate transition profile is illustrated in Fig.~\ref{fig:doserate-profile}).

\subsection{Order-of-Magnitude Correspondence with Initial SSB and DSB Yields}\label{subsec:micro}

Using standard low-LET initial DNA lesion yields ($\sim 1{,}000$~SSBs and $\sim 30$~DSBs per diploid mammalian cell per Gy), we check the microscopic order-of-magnitude consistency of our macroscopic parameters under both the nominal $1~\mathrm{R} = 0.01$~Gy convention and the $1~\mathrm{R} = 0.87$~cGy soft-tissue kerma convention of~\cite{russellHunsicker2012b} ($\sim 15\%$ external-scale shift):
\begin{itemize}
  \item \textbf{(1) OL initial slope and effective mutation-conversion fraction:}
  For a transmitted haploid target CDS of $14{,}295$~bp within a nominal $6.0 \times 10^9$~bp diploid mouse genome, the expected direct SSB count across the 7-locus CDS is $N_{\mathrm{SSB,target}} = 1{,}000 \times (14{,}295 / 6.0 \times 10^9) = 2.383 \times 10^{-3}~\mathrm{Gy}^{-1}$. Comparing this against the initial OL slope $\left.dF_{\mathrm{OL}}/dD\right|_{D=0} = \alpha(F_{\mathrm{OL,max}} - F_{\mathrm{OL,control}}) = 0.247 \times (20.07 - 2.04) \times 10^{-5} = 4.453 \times 10^{-5}~\mathrm{Gy}^{-1}$ defines an \textbf{effective mutation-conversion fraction} (normalized to $1{,}000$~SSB/Gy) of $\varepsilon_{\mathrm{misrepair}} = (4.453 \times 10^{-5})/(2.383 \times 10^{-3}) \approx 1.87\%$ ($2.15\%$ under $1~\mathrm{R} = 0.87$~cGy). We emphasize that $\varepsilon_{\mathrm{misrepair}}$ does \emph{not} measure biochemical repair fidelity of isolated SSBs; rather, it is an effective normalization factor lumping concomitant base lesions, locally multiply damaged sites (LMDS/MDS, $\sim 330/\mathrm{Gy}$ alongside $\sim 2{,}000$ isolated base/SSB lesions per Gy~\cite{unscear2000,adewoye2015}), and small intragenic deletions scored within OL (contrasted against normal replicative mismatch/proofreading error rates of $\sim 5.4 \times 10^{-9}$/bp/generation, which rise $17.2$-fold in proofreading-deficient \textit{Pold1}$^{\mathrm{exo/exo}}$ mice~\cite{uchimura2015}).
  \item \textbf{(2) LL two-track slope and 1-Gy reference-scale DSB coincidence:}
  Taking $N_{\mathrm{DSB}} = 30$~DSB/Gy per diploid cell (noting a $1.33\times$ range up to $40$~DSB/Gy~\cite{unscear2000}, or $1.78\times$ in pair probabilities) and a representative viable deletion-tolerant genomic window $L_{\mathrm{window}} = 4.0$~Mb on the transmitted copy ($p = 4.0 \times 10^6 / 6.0 \times 10^9 = 6.667 \times 10^{-4}$; Section~\ref{subsec:locus-spectra}), the unordered-pair probability of two independent DSBs falling within the window at a $1$-Gy reference dose is
  \[
  P_{\text{2-hit,LL}}(1~\mathrm{Gy}) \approx \binom{30}{2}p^2 = \frac{30 \times 29}{2}\,(6.667 \times 10^{-4})^2 = 1.933 \times 10^{-4}
  \]
  (exact binomial $1 - (1-p)^{30} - 30p(1-p)^{29} = 1.909 \times 10^{-4}$). This 1-Gy reference-scale order-of-magnitude estimate agrees within a factor of \textbf{$1.03$} with the fitted two-track excess slope $\beta_{\mathrm{high}} - \beta_{\mathrm{low}} = (26.49 - 6.61) \times 10^{-5} = 1.988 \times 10^{-4}~\mathrm{Gy}^{-1}$ ($1.18\times$ under $1~\mathrm{R} = 0.87$~cGy; $1.37\times$ relative to total $\beta_{\mathrm{high}}$). Because genuine pairwise coincidence scales as $D^2$ until linearized by chromosome-arm competition (Section~\ref{subsec:multiscale-hierarchy}) and depends on locus-specific deletion tolerance (60--67\% of LL+dy concentrate at the \textit{s} locus), this comparison serves strictly as a microscopic order-of-magnitude consistency check rather than a parameter-free derivation. Finally, the low spontaneous large-deletion baseline ($F_{\mathrm{LL,control}} = 0.74 \times 10^{-5}$) reflects multi-day cellular elimination $\mu_{\mathrm{LL}}$ balancing daily endogenous DSB generation ($r_{\mathrm{eff,LL}} \approx 26.6$~mGy/day $\approx 0.8\text{--}1.1$~DSB/cell/day), cleanly separated from the minute-scale molecular window governing $r_{50}$.
\end{itemize}

\section{Quantitative Comparison Between OL Saturation Scale and Genomic CDS Architecture}\label{sec:cds}

Table~\ref{tab:cds} compiles the protein-coding sequence (CDS) lengths (including stop codons) of the seven SLT marker genes extracted from representative transcripts in the UCSC Genome Browser / NCBI RefSeqSelect mouse reference assembly (GRCm39/mm39)~\cite{ucscGRCm39}.

\begin{table}[htbp]
\centering
\caption{Coding-sequence (CDS) architecture of the seven specific-locus target genes on mouse assembly GRCm39/mm39 and conditional per-locus transmitted contributions under a one-mutation-per-cell reference scale.\label{tab:cds}}
\small
\begin{tabular}{clcrr}
\toprule
Locus & Gene Symbol & Chromosome & Haploid CDS (bp) & Reference Transmitted Contribution ($\times 10^{-5}$) \\
\midrule
\textit{a}  & \textit{Asip}  & 2  & 396     & 0.57 \\
\textit{b}  & \textit{Tyrp1} & 4  & 1{,}614 & 2.31 \\
\textit{c}  & \textit{Tyr}   & 7  & 1{,}602 & 2.29 \\
\textit{d}  & \textit{Myo5a} & 9  & 5{,}487 & 7.84 \\
\textit{p}  & \textit{Oca2}  & 7  & 2{,}502 & 3.58 \\
\textit{se} & \textit{Bmp5}  & 9  & 1{,}365 & 1.95 \\
\textit{s}  & \textit{Ednrb} & 14 & 1{,}329 & 1.90 \\
\midrule
\multicolumn{3}{l}{Target 7-locus total} & 14{,}295 & 20.43 \\
\multicolumn{3}{l}{Diploid whole-genome CDS ($2\mathrm{N}$)} & 69{,}979{,}710 & --- (reference denominator) \\
\bottomrule
\end{tabular}

\smallskip
\parbox{0.96\textwidth}{\footnotesize Note: ``Reference Transmitted Contribution'' is defined conditionally as $(\text{target } 2\mathrm{N}\text{ CDS} \div \text{total } 2\mathrm{N}\text{ CDS}) \times 1/2$ assuming an irradiated diploid stem-cell lineage retains an average of $m = 1$ recoverable loss-of-function (LoF) fixed coding mutation. Their sum ($20.43 \times 10^{-5}$) gives $F_{\mathrm{OL,limit}}(1)$. Listed CDS lengths are haploid (\texttt{ncbiRefSeqSelect}, GRCm39/mm39).}
\end{table}

Because SLT frequencies measure visible recessive phenotypes transmitted via the paternal allele ($1/2$ meiotic transmission probability per heterozygous locus), if a surviving diploid spermatogonial stem cell (total $2\mathrm{N}$ CDS $= 69{,}979{,}710$~bp) retains an average of $m$ SLT-recoverable loss-of-function (LoF) fixed coding mutations distributed uniformly across coding DNA, the expected transmitted seven-locus frequency ($2\mathrm{N}$ target CDS $= 28{,}590$~bp) is
\[
F_{\mathrm{OL,limit}}(m) \;=\; m\,\frac{28{,}590}{69{,}979{,}710}\times\frac{1}{2} \;=\; m\times 2.043\times 10^{-4} = m\times 20.43\times 10^{-5}.
\]
In particular, the $m = 1$ reference scale (an average of one recoverable fixed LoF coding mutation per surviving stem-cell lineage) equals $F_{\mathrm{OL,limit}}(1) = 20.43 \times 10^{-5}$.

Independently, our unconstrained six-parameter common-denominator Poisson quasi-MLE fit to the irradiated SLT data (Section~\ref{sec:params}) yields $F_{\mathrm{OL,max}} = 20.07 \times 10^{-5}$, matching $98.2\%$ ($-1.8\%$) of the $m = 1$ genomic CDS reference value ($81.3\%$ for the legacy weighted-$\chi^2$ benchmark $16.60 \times 10^{-5}$). Crucially, however, as shown in Appendix~\ref{app:stats}, the upper 95\% profile-likelihood confidence bound on $F_{\mathrm{OL,max}}$ is open ($[13.03, \infty) \times 10^{-5}$), and across the 15 OL points alone the saturating curve is statistically indistinguishable from linear induction coupled with weak lethal selection ($\Delta\mathrm{AIC} = 0.09$). Accordingly, this $98.2\%$ proximity does \emph{not} demonstrate that coding-sequence saturation is the operative biological mechanism; rather, we interpret it strictly as an \textbf{independent quantitative scale consistency} showing that the point estimate of $F_{\mathrm{OL,max}}$ coincides in order and magnitude with the $m \approx 1$ coding-genome capacity (subject to the identifiability caveats summarized in Section~\ref{subsec:limitations}).

This $m \approx 1$ recoverable-LoF scale is fully compatible with high neutral somatic or mutator SNV burdens observed in intestinal crypts~\cite{cagan2022} and \textit{Pold1} mice~\cite{uchimura2015}, because synonymous and tolerated missense substitutions do not trigger visible LoF phenotypes or cell-autonomous haploinsufficiency; extrapolating $m \approx 0.98$ across the full $6.0 \times 10^9$~bp diploid genome ($\times 85.7$) corresponds to $\sim 84$ total mutations per diploid cell ($\sim 42$ per transmitted F1 haploid genome), comparable in scale to the $3$-Gy WGS projections examined in Section~\ref{subsec:wgs}. Furthermore, dividing $F_{\mathrm{OL,control}} = 2.04 \times 10^{-5}$ by the haploid $7$-locus CDS ($14{,}295$~bp) yields an effective phenotype-visible spontaneous rate of $1.43 \times 10^{-9}$ per coding bp per generation, corresponding to $\sim 26\text{--}37\%$ of direct mouse germline WGS spontaneous SNV rates ($5.4 \times 10^{-9}$~\cite{uchimura2015} and $3.9 \times 10^{-9}$~\cite{lindsay2019} per bp per generation) and resolving the historical $\sim 6.7$-fold discrepancy inferred when pooling LL deletions into per-base SLT rate estimates~\cite{uchimura2015}. By contrast, hypervariable minisatellite loci (e.g., paternal \textit{Ms6hm}, rising from $8.4\%$ to $19\%$ at $6$~Gy, and untargeted maternal-allele instability after spermatozoal irradiation~\cite{niwaKominami2001,bouffler2006}) obey non-targeted instability mechanisms outside the scope of stable protein-coding CDS scaling~\cite{matesic2001,roix2001}.

\section{Empirical Data Analysis and Identified Parameters}\label{sec:params}

We analyzed all 16 experimental conditions (15 irradiated groups plus the pooled non-irradiated control, totaling $1{,}920{,}174$ scored offspring) compiled from Table~1 (exposure rates and radiation sources), Table~2 (exact offspring denominators $N_{\mathrm{offspring}}$ and attributed lesion counts), and Table~3 (frequencies) of Russell and Hunsicker (2012)~\cite{russellHunsicker2012b}. Throughout the main analysis we adopt the nominal conversion $1~\mathrm{R} = 0.01$~Gy; because Footnote~2 of~\cite{russellHunsicker2012b} (p.~555) notes an absorbed soft-tissue dose conversion of $1~\mathrm{R} = 0.87$~cGy, we explicitly report sensitivity to this $13\%$ uniform dose-scale factor in Appendix~\ref{app:stats} (which leaves $\beta_{\mathrm{high}}/\beta_{\mathrm{low}}$, $\mathrm{Dev}$, and $\mathrm{AIC}$ strictly invariant while shifting external per-Gy quantities such as $\alpha$, $r_{50}$, $\varepsilon_{\mathrm{misrepair}}$, and WGS projections by $13\text{--}15\%$).

Table~\ref{tab:params} lists the canonical \textbf{Poisson quasi-maximum-likelihood parameter set (Poisson quasi-MLE)} used consistently across every table and theoretical curve in this paper.

\begin{table}[htbp]
\centering
\caption{Canonical parameters of the two-component cell-dynamics model identified via common-denominator Poisson quasi-MLE (nominal SI convention $1~\mathrm{R} = 0.01$~Gy; mutation frequencies in units of $10^{-5}$).\label{tab:params}}
\footnotesize
\setlength{\tabcolsep}{2.5pt}
\begin{tabular}{llp{4.3cm}ll}
\toprule
Component & Symbol & Physical Meaning & Poisson quasi-MLE & Role \\
\midrule
OL & $F_{\mathrm{OL,control}}$ & Spontaneous control OL frequency & $2.04 \times 10^{-5}$ & Fixed baseline \\
OL & $F_{\mathrm{OL,max}}$ & OL saturation scale (asymptotic ceiling) & $20.07\ (\times 10^{-5})$ & Quasi-MLE fit \\
OL & $\alpha$ & 1-hit OL sensitivity / bending coefficient & $0.247\ \mathrm{Gy}^{-1}$ & Quasi-MLE fit \\
LL & $F_{\mathrm{LL,control}}$ & Spontaneous control LL+dy frequency & $0.74 \times 10^{-5}$ & Fixed baseline \\
LL & $\beta_{\mathrm{low}}$ & Chronic LL induction slope (1-track floor) & $6.61\ (\times 10^{-5}\,\mathrm{Gy}^{-1})$ & Quasi-MLE fit \\
LL & $\beta_{\mathrm{high}}$ & Acute LL induction slope (1+2-track plateau) & $26.49\ (\times 10^{-5}\,\mathrm{Gy}^{-1})$ & Quasi-MLE fit \\
LL & $r_{50}$ & Half-saturation dose rate for 2-track LL & $0.0588\ \mathrm{Gy/min}$ & Quasi-MLE fit \\
LL & $\gamma$ & Excess stem-cell lethal selection coefficient & $0.174\ \mathrm{Gy}^{-1}$ & Quasi-MLE fit \\
\midrule
Endogenous & $r_{\mathrm{eff,LL}}$ & DSB-equivalent background ($26.6$~mGy/day) & $1.85 \times 10^{-5}\ \mathrm{Gy/min}$ & Reference (unfitted) \\
OL & $r_{\mathrm{eff,OL}}$ & Control age-accumulation upper bound & $\lesssim 1.6\text{--}2.9\ \mathrm{mGy/day}$ & Derived bound \\
\bottomrule
\end{tabular}

\smallskip
\parbox{0.96\textwidth}{\footnotesize Note: Fitted across $N = 30$ irradiated points (15 conditions $\times$ 2 components) using exact common denominators $N_{\mathrm{offspring}}$ from Russell and Hunsicker (2012) Table~2 (95\% profile-likelihood CIs, weighted-$\chi^2$ free fits, and $1~\mathrm{R} = 0.87$~cGy conversions are given in Appendix~\ref{app:stats}). Control baselines ($F_{\mathrm{OL,control}}, F_{\mathrm{LL,control}}$), endogenous DSB reference $r_{\mathrm{eff,LL}}$~\cite{manabeBando2013,bando2019}, and the $r_{\mathrm{eff,OL}}$ bound ($T_{\mathrm{age}} = 150\text{--}270$~d, Section~\ref{subsec:ol-age}) are not free fitting parameters.}
\end{table}

\subsection{Goodness of Fit, Fair One-Component Model Comparisons, and Sensitivity Summary}\label{subsec:stats}

\paragraph{Common-Denominator Poisson Quasi-Likelihood Objective}
Across the 15 irradiated groups ($840{,}972$ total offspring; $N = 30$ OL and LL+dy observations) with fixed control baselines, the model has $k = 6$ free parameters $\boldsymbol{\theta} = (F_{\mathrm{OL,max}}, \alpha, \beta_{\mathrm{low}}, \beta_{\mathrm{high}}, r_{50}, \gamma)$ and $\nu = N - k = 24$ degrees of freedom. Because Gaussian Neyman-$\chi^2$ weighting by empirical standard errors $\sigma_i$ over-weights downward Poisson fluctuations in low-count cells (Appendix~\ref{app:stats}), we maximize the exact common-denominator log-likelihood directly from the Table~2 offspring counts $N_{\mathrm{offspring},g}$ and attributed counts $n_i$. Because five conditions (\#2, \#9, \#13, \#15, \#16) contain fractional counts from proportional $\mathrm{NT(dl)}$ allocation whose allocation variance cannot be propagated without the unpublished raw ledger counts, we term this objective \textbf{Poisson quasi-likelihood (quasi-MLE)}, while reporting standard weighted $\chi^2$ alongside it.

\paragraph{Goodness of Fit and Profile-Likelihood Intervals}
At the canonical rounded quasi-MLE parameters (Table~\ref{tab:params}; deviance difference $< 10^{-4}$ from unrounded optimum), total Poisson deviance is $\mathrm{Dev} = 23.92$ ($\mathrm{Dev}/\nu = 1.00$ [$0.997$], Pearson $\chi^2 = 23.72$, weighted $\chi^2 = 31.03$, $\chi^2/\nu = 1.29$), showing no global overdispersion. The LL induction slope ratio is $\beta_{\mathrm{high}}/\beta_{\mathrm{low}} = 4.01$ with a 95\% profile-likelihood confidence interval of $[2.85, 5.75]$, consistent with the ``$>3.4$'' ratio noted by Russell and Hunsicker~\cite{russellHunsicker2012b}.

\paragraph{Comparisons Against Fair One-Component Competitors}
To test whether OL/LL dynamical separation is statistically warranted beyond trivial baseline differences, we compared our model on the exact same 30-point common-denominator Poisson quasi-likelihood against a hierarchy of one-component competitors (Table~\ref{tab:app-aic} in Appendix~\ref{app:stats}; because flexible constant-ratio models impart a humped dose-rate curve $w H(D,r)$ to OL as well, they are non-nested relative to our strictly dose-rate-independent OL model, so we rely on AIC and BIC rather than $\chi^2_1$ likelihood-ratio $p$-values). The two-component quasi-MLE outperforms the one-component WAM ODE model ($k = 4$) by $\Delta\mathrm{AIC} = +57.8$ ($\Delta\mathrm{BIC} = +55.0$). More stringently, even against the \textbf{fairest flexible one-component constant-ratio hump models ($k = 5$)} that match the exact empirical control baselines ($2.04$ and $0.74$) and impose a shared dose-rate/hump response with constant split ratio $w$ strictly on the radiation-induced increments, the two-component model retains a decisive advantage of $\Delta\mathrm{AIC} = +12.1$ ($\Delta\mathrm{BIC} = +10.7$, unattenuated control \texttt{1C-fairA}) to $\Delta\mathrm{AIC} = +14.0$ ($\Delta\mathrm{BIC} = +12.6$, attenuated control \texttt{1C-fairB}), and $\Delta\mathrm{AIC} = +17.4$ against whole-curve constant-ratio scaling (\texttt{1C-whole}). Conversely, when evaluated solely on the 15 pooled Total frequencies ($N = 15$), our model still beats one-component WAM ($k = 3$) by $\Delta\mathrm{AIC} = +38.4$, but cannot outperform a free 4-parameter single-hump fit on Total alone ($\mathrm{AIC} = 87.84$ vs.\ $89.88$, where direct 6-parameter Total optimization degenerates to the $\beta_{\mathrm{low}} \to 0$ boundary)---confirming that empirical OL/LL lesion separation is essential to resolve the two dynamics.

\section{Verification and Visualization Across All 16 Experimental Conditions}\label{sec:validation}

\begin{figure}[tbp]
\centering
\includegraphics[width=0.99\textwidth]{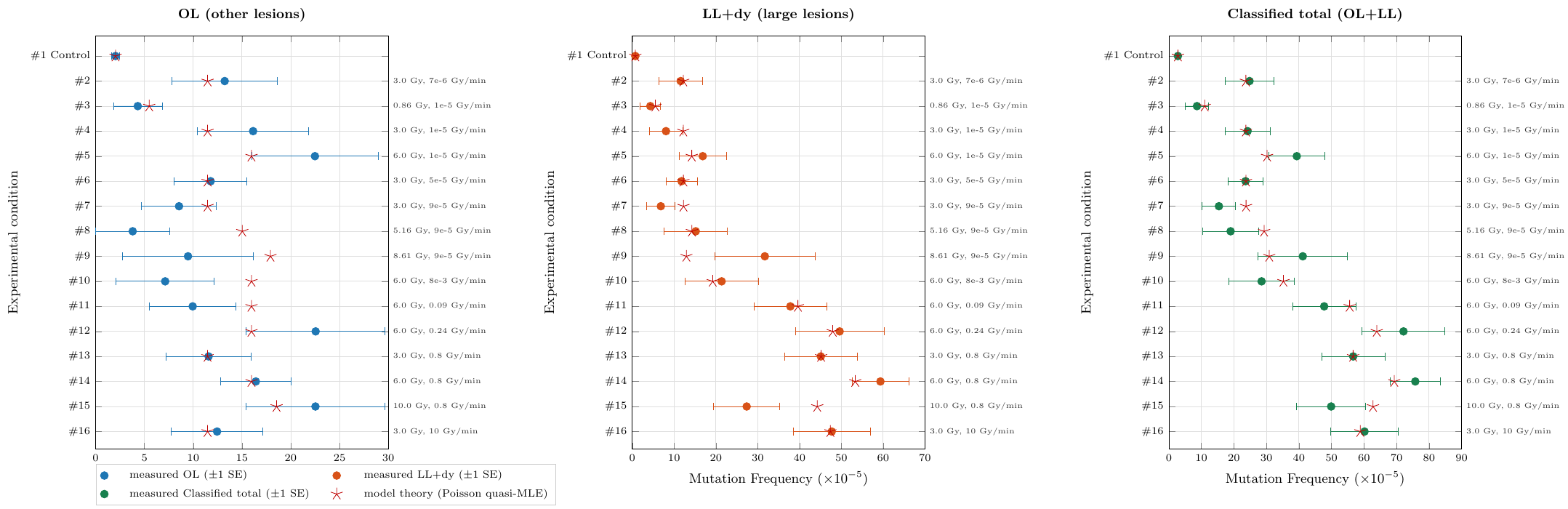}
\caption{Condition-by-condition forest plot across all 16 Mega-mouse experimental groups (\#1 control and \#2--\#16 irradiated) for OL, LL+dy, and Classified Total ($\mathrm{OL}+\mathrm{LL{+}dy}$). Circles with horizontal bars show observed frequencies $\pm 1$ Poisson $\mathrm{SE}$; stars mark canonical Poisson quasi-MLE predictions (Table~\ref{tab:params}).\label{fig:forest16}}
\end{figure}

\begin{figure}[tbp]
\centering
\includegraphics[width=0.99\textwidth]{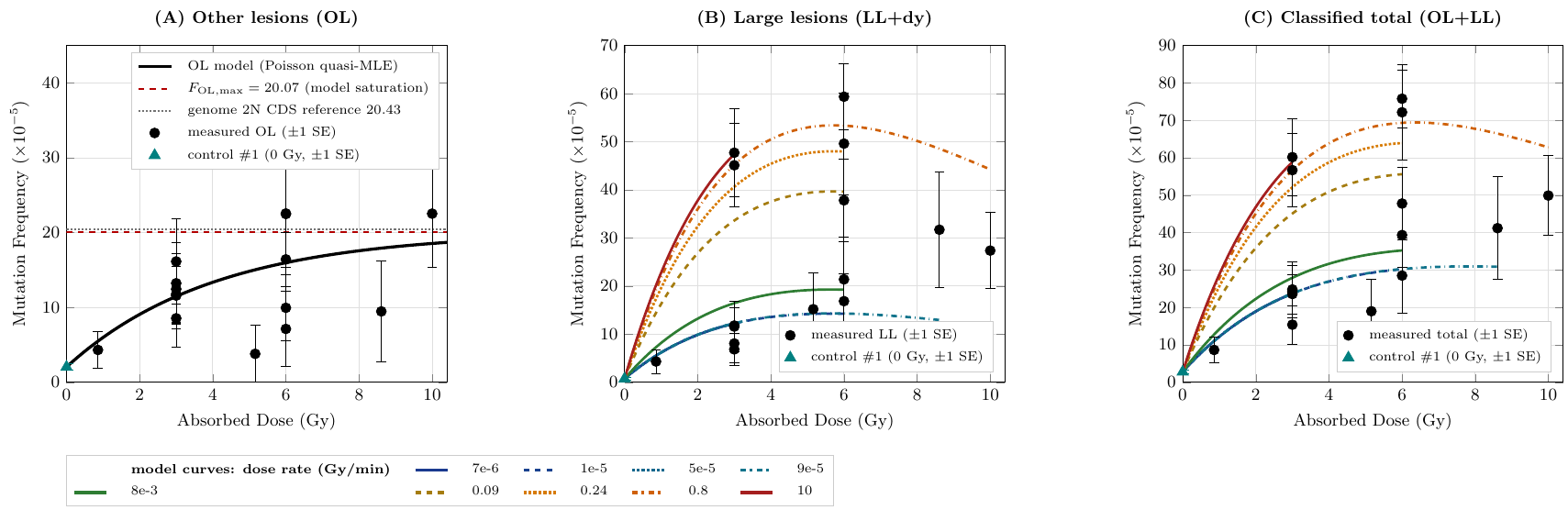}
\caption{Integrated absorbed-dose comparison ($0\text{--}10$~Gy) for (A) Other lesions (OL), (B) Large lesions (LL+dy), and (C) Classified total ($\mathrm{OL}+\mathrm{LL{+}dy}$). Curves show canonical Poisson quasi-MLE trajectories at each experimental dose rate; error bars denote $\pm 1~\mathrm{SE}$.\label{fig:dose-integrated}}
\end{figure}

\begin{figure}[tbp]
\centering
\includegraphics[width=0.99\textwidth]{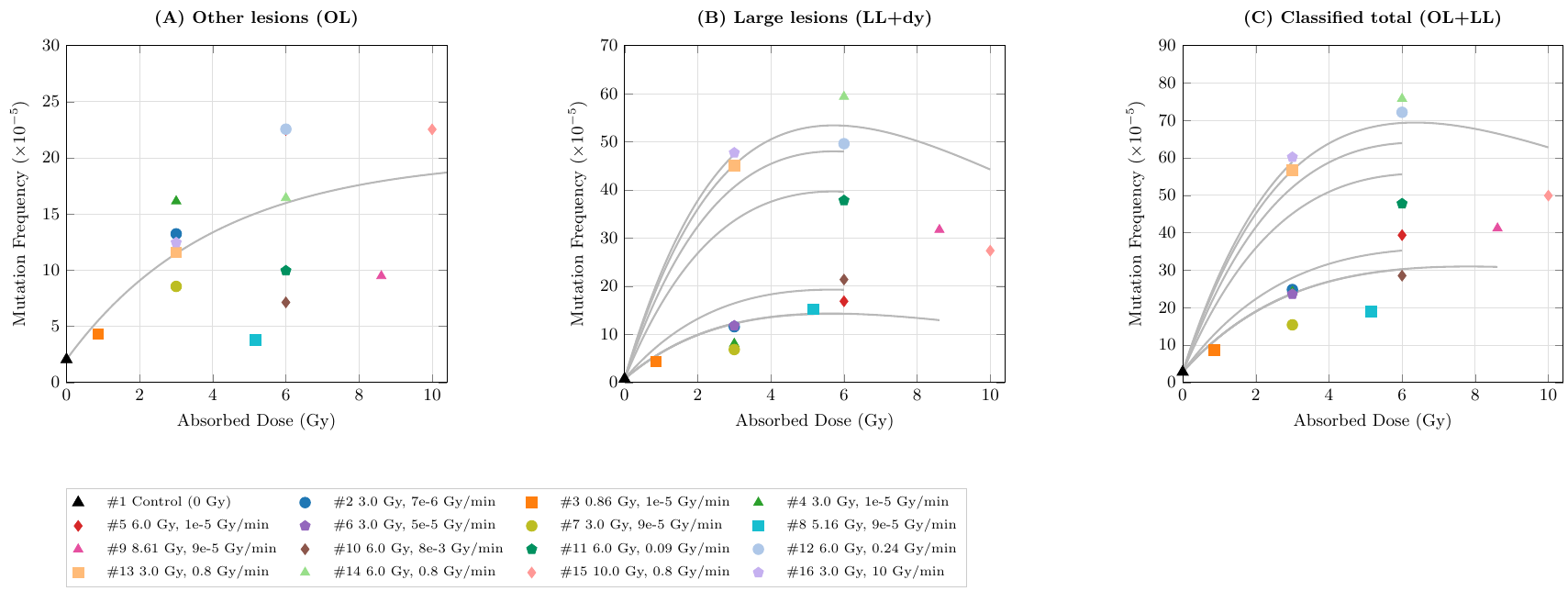}
\caption{Condition-resolved absorbed-dose comparison identifying each of the 16 experimental groups (\#1--\#16) by distinct marker symbol and color against the corresponding model trajectories.\label{fig:dose-individual}}
\end{figure}

To evaluate model fidelity from complementary perspectives, we confront the canonical Poisson quasi-MLE predictions against the empirical observations across three distinct visual projections (Figs.~\ref{fig:forest16}--\ref{fig:dose-individual}), alongside Fig.~\ref{fig:doserate-profile} in Section~\ref{subsec:ll-dyn}:
\begin{itemize}
  \item \textbf{Condition-by-condition forest plot (Fig.~\ref{fig:forest16}):} Displays all 16 experimental conditions (\#1--\#16) row by row, comparing observed frequencies ($\pm 1~\mathrm{SE}$ error bars) against model predictions (stars). Across the 30 irradiated OL and LL+dy points, $21$ ($70\%$) fall within $\pm 1~\mathrm{SE}$.
  \item \textbf{Dose-rate response profile (Fig.~\ref{fig:doserate-profile}):} Demonstrates horizontal OL invariance across $10^{-6}$ to $10$~Gy/min alongside the sigmoidal LL+dy transition centered at $r_{50} = 0.0588$~Gy/min.
  \item \textbf{Integrated and condition-resolved absorbed-dose plots (Figs.~\ref{fig:dose-integrated} and~\ref{fig:dose-individual}):} Superimpose all measurements onto a common absorbed-dose axis ($0\text{--}10$~Gy) against the OL saturation curve, rate-stratified LL humped curves, and classified Total curves.
\end{itemize}

\subsection{Condition-Wise Quantitative Comparison, Standardized Residuals, and Anchor Sensitivity}\label{subsec:residuals}

Table~\ref{tab:conditions} tabulates the empirical frequencies ($\pm 1~\mathrm{SE}$), radiation sources, canonical model predictions, and unstandardized Total residuals across all 16 conditions.

\begin{landscape}
\begin{table}[htbp]
\centering
\caption{Quantitative comparison between observed ($\pm 1~\mathrm{SE}$) and theoretical mutation frequencies across all 16 experimental conditions for OL, LL+dy, and Classified Total ($\times 10^{-5}$).\label{tab:conditions}}
\scriptsize
\setlength{\tabcolsep}{3.0pt}
\begin{longtable}{clccccccccc}
\toprule
No. & Exposure Condition (Radiation Source) & Dose (Gy) & Dose Rate (Gy/min) & OL Obs $\pm$ SE & OL Model & LL Obs $\pm$ SE & LL Model & Total Obs $\pm$ SE & Total Model & Residual \\
\midrule
\endfirsthead
\toprule
No. & Exposure Condition (Radiation Source) & Dose (Gy) & Dose Rate (Gy/min) & OL Obs $\pm$ SE & OL Model & LL Obs $\pm$ SE & LL Model & Total Obs $\pm$ SE & Total Model & Residual \\
\midrule
\endhead
\midrule
\endfoot
\bottomrule
\endlastfoot
\#1  & Control (non-irradiated) & 0.00 & 0.000000 & $2.04\,(\pm 0.43)$ & 2.04 & $0.74\,(\pm 0.26)$ & 0.74 & $2.78\,(\pm 0.50)$ & 2.78 & $+0.00$ \\
\#2  & $0.0007$~R/min \textbar{} $300$~R ($^{137}\mathrm{Cs}\ \gamma$) & 3.00 & 0.000007 & $13.23\,(\pm 5.40)$ & 11.48 & $11.58\,(\pm 5.18)$ & 12.21 & $24.81\,(\pm 7.48)$ & 23.69 & $-1.12$ \\
\#3  & $0.001$~R/min \textbar{} $86$~R ($^{137}\mathrm{Cs}\ \gamma$) & 0.86 & 0.000010 & $4.32\,(\pm 2.49)$ & 5.49 & $4.32\,(\pm 2.49)$ & 5.53 & $8.64\,(\pm 3.52)$ & 11.02 & $+2.38$ \\
\#4  & $0.001$~R/min \textbar{} $300$~R ($^{137}\mathrm{Cs}\ \gamma$) & 3.00 & 0.000010 & $16.14\,(\pm 5.71)$ & 11.48 & $8.07\,(\pm 4.03)$ & 12.21 & $24.21\,(\pm 6.99)$ & 23.69 & $-0.52$ \\
\#5  & $0.001$~R/min \textbar{} $600$~R ($^{137}\mathrm{Cs}\ \gamma$) & 6.00 & 0.000010 & $22.48\,(\pm 6.49)$ & 15.97 & $16.86\,(\pm 5.62)$ & 14.23 & $39.34\,(\pm 8.58)$ & 30.20 & $-9.14$ \\
\#6  & $0.005$~R/min \textbar{} $300$~R ($^{137}\mathrm{Cs}\ \gamma$) & 3.00 & 0.000050 & $11.79\,(\pm 3.73)$ & 11.48 & $11.79\,(\pm 3.73)$ & 12.23 & $23.58\,(\pm 5.27)$ & 23.71 & $+0.13$ \\
\#7  & $0.009$~R/min \textbar{} $3.0$~Gy ($^{137}\mathrm{Cs}\ \gamma$) & 3.00 & 0.000090 & $8.55\,(\pm 3.83)$ & 11.48 & $6.84\,(\pm 3.42)$ & 12.26 & $15.39\,(\pm 5.14)$ & 23.74 & $+8.35$ \\
\#8  & $0.009$~R/min \textbar{} $5.16$~Gy ($^{137}\mathrm{Cs}\ \gamma$) & 5.16 & 0.000090 & $3.80\,(\pm 3.80)$ & 15.03 & $15.19\,(\pm 7.60)$ & 14.26 & $18.99\,(\pm 8.50)$ & 29.29 & $+10.30$ \\
\#9  & $0.009$~R/min \textbar{} $8.61$~Gy ($^{137}\mathrm{Cs}\ \gamma$) & 8.61 & 0.000090 & $9.47\,(\pm 6.70)$ & 17.92 & $31.71\,(\pm 11.99)$ & 12.95 & $41.18\,(\pm 13.74)$ & 30.87 & $-10.31$ \\
\#10 & $0.8$~R/min \textbar{} $6.0$~Gy ($^{137}\mathrm{Cs}\ \gamma$) & 6.00 & 0.008000 & $7.13\,(\pm 5.04)$ & 15.97 & $21.38\,(\pm 8.73)$ & 19.25 & $28.51\,(\pm 10.08)$ & 35.22 & $+6.71$ \\
\#11 & $9$~R/min \textbar{} $6.0$~Gy (X) & 6.00 & 0.090000 & $9.95\,(\pm 4.45)$ & 15.97 & $37.81\,(\pm 8.67)$ & 39.62 & $47.76\,(\pm 9.75)$ & 55.59 & $+7.83$ \\
\#12 & $24$~R/min \textbar{} $6.0$~Gy ($^{60}\mathrm{Co}\ \gamma$) & 6.00 & 0.240000 & $22.55\,(\pm 7.13)$ & 15.97 & $49.60\,(\pm 10.58)$ & 47.95 & $72.15\,(\pm 12.76)$ & 63.92 & $-8.23$ \\
\#13 & $72\text{--}90$~R/min \textbar{} $3.0$~Gy (X) & 3.00 & 0.800000 & $11.58\,(\pm 4.38)$ & 11.48 & $45.10\,(\pm 8.68)$ & 45.17 & $56.68\,(\pm 9.72)$ & 56.65 & $-0.03$ \\
\#14 & $72\text{--}90$~R/min \textbar{} $6.0$~Gy (X) & 6.00 & 0.800000 & $16.42\,(\pm 3.58)$ & 15.97 & $59.35\,(\pm 6.81)$ & 53.34 & $75.77\,(\pm 7.69)$ & 69.31 & $-6.46$ \\
\#15 & $72\text{--}90$~R/min \textbar{} $10.0$~Gy (X) & 10.00 & 0.800000 & $22.53\,(\pm 7.13)$ & 18.54 & $27.37\,(\pm 7.90)$ & 44.24 & $49.90\,(\pm 10.64)$ & 62.78 & $+12.88$ \\
\#16 & $1000$~R/min \textbar{} $3.0$~Gy (X) & 3.00 & 10.000000 & $12.45\,(\pm 4.70)$ & 11.48 & $47.71\,(\pm 9.21)$ & 47.38 & $60.16\,(\pm 10.34)$ & 58.86 & $-1.30$ \\
\end{longtable}

\vspace{2pt}
\parbox{0.96\linewidth}{\footnotesize Note: Exposure conditions and radiation sources (X denotes $250$~kVp X-rays) follow Russell and Hunsicker (2012)~\cite{russellHunsicker2012b} Tables~1--2 ($840{,}972$ irradiated and $1{,}079{,}202$ control offspring). ``Total Obs'' denotes classified totals ($\mathrm{OL} + \mathrm{LL{+}dy}$, including allocated $\mathrm{NT(dl)}$ counts); unclassified ($\mathrm{IN}$) mutants are recorded separately in Table~2 of~\cite{russellHunsicker2012b} ($26.8\%$ [$11/41$] in controls; $0\%$ [\#2, \#3] to $27.3\%$ [$3/11$, \#10] across irradiated groups; $18.3\%$ [$5.3/29$] at single $1{,}000$~R [\#15]). ``Residual'' is defined as $\mathrm{Total\ Model} - \mathrm{Total\ Obs}$ (distinct in sign from the standardized residual $\delta_X \equiv (F_{\mathrm{obs},X} - F_{\mathrm{model},X})/\mathrm{SE}_X$ analyzed in Section~\ref{subsec:residuals}).}
\end{table}
\end{landscape}

Defining the component-wise standardized deviation $\delta_X \equiv (F_{\mathrm{obs},X} - F_{\mathrm{model},X})/\mathrm{SE}_X$, $21/30$ irradiated points ($70\%$) and $11/15$ Classified Total points satisfy $|\delta_X| \le 1$. Group-mean standardized residuals under Poisson quasi-MLE are $+0.08\sigma$ (OL) and $-0.21\sigma$ (LL; combined $-0.07\sigma$) across high-dose-rate conditions ($r \ge 0.09$~Gy/min), and $-0.55\sigma$ (OL) and $-0.11\sigma$ (LL; combined $-0.33\sigma$) across low-dose-rate conditions.

Among the nine points with $|\delta_X| > 1$, only chronic $8.61$-Gy LL (\#9, $\delta_{\mathrm{LL}} = +1.56$) lies above the model, whereas the remaining eight lie below (OL: \#8 $-2.96$, \#9 $-1.26$, \#10 $-1.75$, \#11 $-1.35$, with \#5 near $+1.00$; LL: \#4 $-1.03$, \#7 $-1.58$, \#15 $-2.13$), including four consecutive negative OL residuals across \#8--\#11. Condition~\#8 OL reflects a single observed mutant ($3.80 \pm 3.80$, $100\%$ relative error), where empirical Poisson $\mathrm{SE}$ shrinkage exaggerates $|\delta_{\mathrm{OL}}|$, whereas \#15 LL ($10$~Gy acute: observed $27.37 \pm 7.90$ vs.\ predicted $44.24$) reflects sharper empirical high-dose attenuation than a single exponential $\exp(-\gamma D)$. Leave-one-out refitting (Appendix~\ref{app:stats}) confirms that excluding \#8 barely perturbs any parameter ($F_{\mathrm{OL,max}} = 20.84$, $\beta_{\mathrm{high}}/\beta_{\mathrm{low}} = 4.03$), whereas excluding the sole $10$-Gy acute anchor \#15 shifts $\gamma$ ($0.174 \to 0.071~\mathrm{Gy}^{-1}$) and $r_{50}$ ($0.0588 \to 0.175$~Gy/min, $\beta_{\mathrm{high}}/\beta_{\mathrm{low}} = 4.36$), identifying single-anchor dependence at $10$~Gy as an explicit structural limitation of the single-exponential survival term (see also Section~\ref{subsec:multiscale-hierarchy}).

\subsection{Profile-Likelihood Verification of Neutral OL Retention (\texorpdfstring{$\lambda_{\mathrm{OL}} \to 0$}{lambda\_OL -> 0}) and Endogenous OL Background}\label{subsec:ol-retention}

We tested the two simplifying assumptions underlying Eq.~\eqref{eq:ol-solution}---(i) neutral retention ($\lambda_{\mathrm{OL}} = 0$) and (ii) small endogenous OL induction rate during exposure ($r_{\mathrm{eff,OL}} \ll r_{\mathrm{eff,LL}}$)---against the 15 irradiated OL counts using both conditional 1D Poisson deviance ($2\Delta\ln L$) scans at fixed $(F_{\mathrm{OL,max}}, \alpha)$ and full three-parameter profile quasi-likelihood scans freely re-optimizing $(F_{\mathrm{OL,max}}, \alpha)$ at each grid point (one-sided 90\% and 95\% thresholds $2\Delta\ln L = 1.64$ and $2.71$; Appendix~\ref{app:stats}).

First, introducing $\lambda_{\mathrm{OL}} \ge 0$ into Eq.~\eqref{eq:ol-dyn}, both conditional and full profile likelihoods attain their optimum strictly at the boundary $\lambda_{\mathrm{OL}} = 0$ ($\mathrm{Dev}_{\mathrm{OL}} = 11.78$). The conditional scan yields one-sided upper bounds $\lambda_{\mathrm{OL}} < 6.11 \times 10^{-7}~\mathrm{min}^{-1}$ (90\%, half-life $> 788$~days) and $< 9.46 \times 10^{-7}~\mathrm{min}^{-1}$ (95\%, half-life $> 509$~days); full profile re-optimization likewise constrains $\lambda_{\mathrm{OL}} < 6.70 \times 10^{-7}~\mathrm{min}^{-1}$ (90\%, $> 719$~days) and $< 1.09 \times 10^{-6}~\mathrm{min}^{-1}$ (95\%, $> 441$~days), exceeding the longest $300\text{--}417$-day exposures and strongly supporting neutral OL retention.

Second, parameterizing the endogenous OL induction term during exposure as $f\,r_{\mathrm{eff,LL}}$ ($r_{\mathrm{eff,LL}} = 1.85 \times 10^{-5}$~Gy/min), setting $f = 1.0$ with $(F_{\mathrm{OL,max}}, \alpha)$ held at Table~\ref{tab:params} adds $\sim 8$~Gy of endogenous equivalent dose over a 300-day exposure, predicting an inverted dose-rate trend at $3.00$~Gy ($18.86 \to 11.48 \times 10^{-5}$ from $7 \times 10^{-6}$ to $10$~Gy/min) and worsening deviance by $2\Delta\ln L = +3.07$ (conditional optimum $f = 0.170$, 90\% bound $f < 0.614$, 95\% bound $f < 0.811$; retaining an equilibrium turnover rate $\lambda_{\mathrm{eq}} = 4.04 \times 10^{-5}~\mathrm{min}^{-1}$ worsens deviance by $+49.79$). However, under full profile re-optimization of $(F_{\mathrm{OL,max}}, \alpha)$, downward adjustment of $\alpha$ ($0.247 \to 0.153~\mathrm{Gy}^{-1}$, $F_{\mathrm{OL,max}} = 21.69$) partially absorbs chronic background accumulation (profile optimum $f = 0.32$ with $2\Delta\ln L = -1.395$ relative to $f = 0$; 90\% bound $f < 0.90$, 95\% bound $f < 1.17$, with $f = 1.0$ at $+2.04 < 2.71$ above the profile minimum). Thus, while $f = 1.0$ is rejected conditionally, the primary constraint establishing $r_{\mathrm{eff,OL}} \ll r_{\mathrm{eff,LL}}$ ($f \lesssim 0.06\text{--}0.11$) comes from the non-irradiated control age-accumulation bound (Section~\ref{subsec:ol-age}) rather than the irradiated OL curve alone.

\section{Discussion}\label{sec:discussion}

\subsection{Biophysical Reinterpretation of ``\texorpdfstring{$\mathrm{DREF} \approx 3$}{DREF approx 3}''}

Whereas classical interpretations of the hereditary dose-rate reduction factor ($\mathrm{DREF} \approx 3$) invoked saturation of a single global DNA repair enzyme system at high dose rates~\cite{goodhead1985,icrp2007,wada2016}, our two-component working hypothesis reinterprets the empirical reduction factor not as a single fundamental constant, but as the weighted composite of two lesion classes governed by distinct kinetics: a dose-rate-independent OL component ($\mathrm{DREF} = 1.0$) and a strongly dose-rate-dependent LL+dy component ($\beta_{\mathrm{high}}/\beta_{\mathrm{low}} = 4.01$, 95\% CI $[2.85, 5.75]$; empirical $3.0$-Gy acute-to-chronic LL ratio $3.8\text{--}7.0$, median $4.9$). Evaluating the offspring-weighted $0\text{--}6$~Gy pooled induced slope ratio ($\mathrm{OL} + \mathrm{LL{+}dy}$) between acute ($r \ge 0.24$~Gy/min) and chronic ($r \le 0.008$~Gy/min) conditions yields $2.10$ in our model versus $2.35$ for the classified empirical counts (comparable in scale to the historical $\approx 3$ ratio including unclassified $\mathrm{IN}$ allocation and radiation-quality differences~\cite{russellKelly1982,russellHunsicker2012b}), naturally explaining why blending flat OL induction with a $\sim 4$-fold LL transition produces an apparent $2\text{--}3$-fold overall reduction.

\subsection{Hierarchical Physical Meaning of Endogenous Background \texorpdfstring{$r_{\mathrm{eff}}$}{r\_eff}}\label{subsec:dsb-scale}

In the single-population LD analysis of Manabe and Bando (2013)~\cite{manabeBando2013}, $r_{\mathrm{eff}} \approx 1.85 \times 10^{-5}$~Gy/min ($0.00185$~R/min $= 26.6$~mGy/day) was inferred from pooled OL+LL frequencies. Here, separating the two pathways interprets $r_{\mathrm{eff,LL}} \approx 26.6$~mGy/day ($1.11$~mGy/h $\approx 9.7$~Gy/year) as the endogenous DSB-generation equivalent background scale, while bounding the fixed-point-mutation equivalent rate an order of magnitude lower at $r_{\mathrm{eff,OL}} \lesssim 1.61\text{--}2.89$~mGy/day---consistent with the control composition ($73\%$ OL vs.\ $27\%$ LL+dy).

Converting $26.6$~mGy/day via standard low-LET yields ($30\text{--}40$~DSB/Gy/cell~\cite{unscear2000}) corresponds to $\approx 0.80\text{--}1.07$ endogenous DSBs per cell per day, sitting near the middle of the $11\text{--}113$~mGy/day bottom-up metabolic ROS estimate of Bando et al.~\cite{bando2019} and within the broader span of mammalian estimates (e.g., Vilenchik and Knudson's~\cite{vilenchikKnudson2003} $\sim 50$ endogenous DSBs per S-phase cycle, which depends strongly on quiescent fraction across $\sim 10\text{--}14$-day spermatogonial division intervals~\cite{klein2010,hara2014}, and Tubiana et al.'s~\cite{tubiana2009} $\le 8$ ROS-induced DSBs/cell/day), as well as \textit{in vivo} chronic mouse benchmarks (undetectable somatic DNA-damage elevation over 5 weeks at $\sim 2.9$~mGy/day in Olipitz et al.~\cite{olipitz2012}, and clear chromosomal/germline responses emerging around $20$~mGy/day versus $1$~mGy/day in 400-day Institute for Environmental Sciences [IES] exposures~\cite{bragaTanaka2018,toki2026}).

\subsection{Locus-Specific Mutation Spectra and Deletion-Tolerant Genomic Architecture}\label{subsec:locus-spectra}

\begin{figure}[tbp]
\centering
\includegraphics[width=0.99\textwidth]{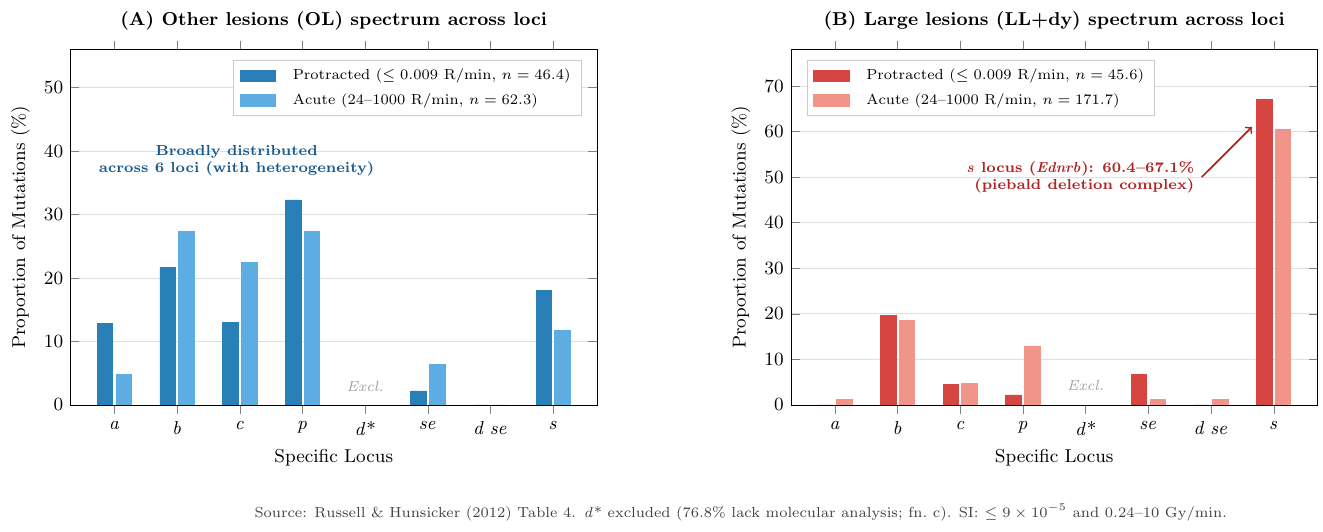}
\caption{Locus-specific mutation spectra across the SLT marker genes for (A) Other lesions (OL) and (B) Large lesions (LL+dy) under protracted ($\le 0.009$~R/min) and acute ($24\text{--}1000$~R/min) exposures, reconstructed from Russell and Hunsicker (2012) Table~4~\cite{russellHunsicker2012b}.\label{fig:locus-spectra}}
\end{figure}

Figure~\ref{fig:locus-spectra} plots the locus-by-locus mutation spectra across the seven SLT markers from Table~4 of Russell and Hunsicker~\cite{russellHunsicker2012b,russell2004} (where locus \textit{d} was excluded because $76.8\%$ lacked molecular analysis, leaving six loci totaling $8{,}808$~bp of haploid CDS, and unclassified \textit{c}-locus mutations were split $2/3$ OL and $1/3$ LL+dy per original Footnote~b). While OL mutations distribute broadly across all six analyzed loci, significant locus-to-locus heterogeneity relative to uniform CDS proportionality (\textit{a}: $4.5\%$, \textit{b}: $18.3\%$, \textit{c}: $18.2\%$, \textit{p}: $28.4\%$, \textit{se}: $15.5\%$, \textit{s}: $15.1\%$) is evident (protracted $\chi^2 = 14.07$, acute $\chi^2 = 7.22$, $\mathrm{df} = 5$, notably under-recovery at \textit{se} [\textit{Bmp5}, $2.2\%$] and enrichment at \textit{a} [$12.9\%$]), indicating that CDS length serves strictly as an aggregate seven-locus first-order scale.

By contrast, LL+dy mutations concentrate dramatically at the \textit{s} (\textit{Ednrb}) locus on chromosome~14 ($67.1\%$ protracted, $60.4\%$ acute) while virtually vanishing at \textit{a} (\textit{Asip}, $0\text{--}1.2\%$). As discussed by Russell and Hunsicker~\cite{russellHunsicker2012b} and mapped genetically across $15.7\text{--}18$~cM (individual deletions up to $11$~cM) by Roix et al.~\cite{roix2001,matesic2001}, this skew reflects flanking essential/haploinsufficient gene density: large deletions around \textit{a} cause embryonic lethality, whereas the \textit{s} locus resides in an expansive gene-sparse ``piebald deletion complex,'' motivating our representative $L_{\mathrm{window}} = 4.0$~Mb viable deletion window in Section~\ref{subsec:micro}.

\subsection{Out-of-Fit Consistency Test Against Split-Dose Fractionation}\label{subsec:split-dose}

\begin{figure}[tbp]
\centering
\includegraphics[width=0.84\textwidth]{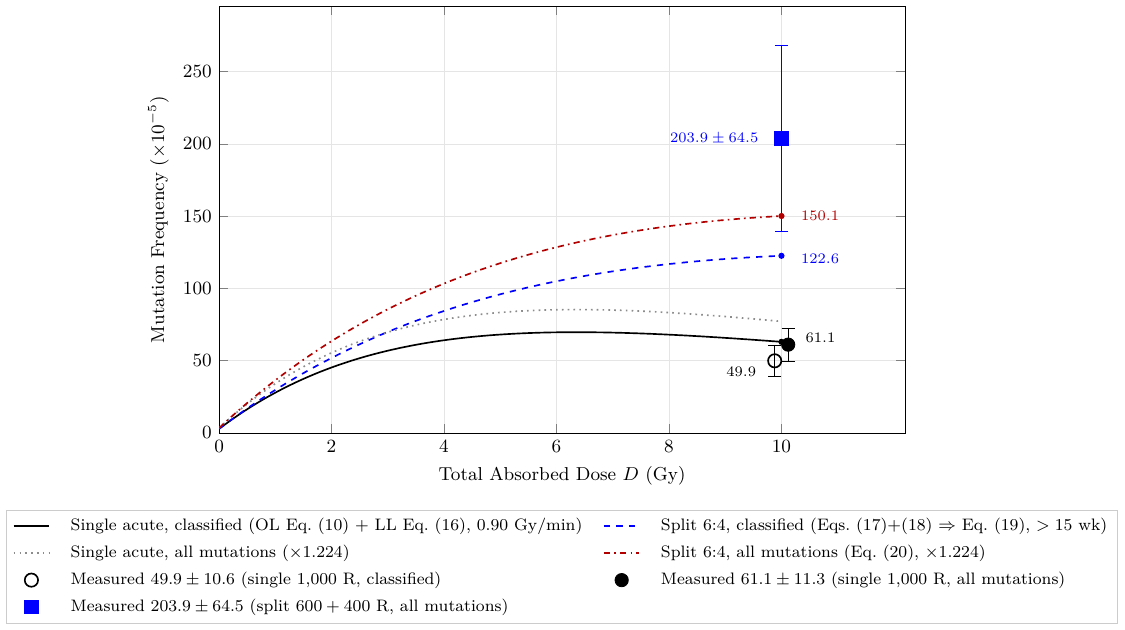}
\caption{Out-of-fit consistency test comparing zero-extra-parameter model trajectories against single acute $1{,}000$~R ($10$~Gy) and $>15$-week fractionated $600~\mathrm{R} + 400~\mathrm{R}$ ($0.90$~Gy/min) observations on both classified ($\mathrm{OL}+\mathrm{LL{+}dy}$) and all-mutation bases ($\pm 1~\mathrm{SE}$).\label{fig:split-pred}}
\end{figure}

As an out-of-fit consistency test of the survival-selection mechanism, we extrapolated our canonical parameters (without refitting) to the classic $1{,}000$-R ($10$-Gy) two-fraction experiment delivering $600~\mathrm{R} + 400~\mathrm{R}$ separated by $>15$~weeks at $90$~R/min ($0.90$~Gy/min; Russell 1962, p.~1725)~\cite{russell1962,searle1974}. Whereas single acute $1{,}000$~R yields $61.1 \pm 11.3 \times 10^{-5}$ for all mutations ($29/47{,}489$; classified total $49.9 \pm 10.6 \times 10^{-5}$ in~\cite{russellHunsicker2012b}; $65.0 \pm 12.1 \times 10^{-5}$ [$29/44{,}649$] in Searle~\cite{searle1974} Table~VII), $>15$-week $600~\mathrm{R} + 400~\mathrm{R}$ fractionation elevates the observed all-mutation frequency to $203.9 \pm 64.5 \times 10^{-5}$ ($10/4{,}904$ offspring; exact 90\% Poisson CI $110.6\text{--}345.9$)~\cite{russellHunsicker2012b,searle1974} (Fig.~\ref{fig:split-pred}; frequencies below in units of $10^{-5}$).

Because OL depends solely on cumulative dose (Section~\ref{subsec:ol-indep}), its $10.0$-Gy prediction is invariant under fractionation:
\begin{equation}\label{eq:split-ol}
F_{\mathrm{OL}}(10.0\,\mathrm{Gy}) = 20.07 - (20.07 - 2.04)\,e^{-0.247\times 10.0} = 18.54.
\end{equation}
For LL+dy across a $>15$-week interval, the first fraction ($D_1 = 6.0$~Gy at $0.90$~Gy/min, $\beta(0.90) = 25.27$) attenuates both $F_{\mathrm{LL,control}} = 0.74$ and first-fraction induction by $\exp(-\gamma D_1)$ (reducing continuously to Eq.~\eqref{eq:ll-response} at $D_2 = 0$). Assuming surviving stem cells repopulate the niche and re-equilibrate across radiosensitive ($S$) and resistant ($R$) states before $D_2 = 4.0$~Gy (full niche reset), surviving first-fraction LL mutants experience balanced baseline survival that cancels in the ratio, while excess selection $\exp(-\gamma D_2)$ acts only on newly induced second-fraction LL mutants:
\begin{align}
F_{\mathrm{LL,split}} &= \bigl[F_{\mathrm{LL,control}} + \beta(0.90)\,D_{1}\bigr]\,e^{-\gamma D_{1}} + \beta(0.90)\,D_{2}\,e^{-\gamma D_{2}} \notag\\
&= \bigl(0.74 + 25.27\times 6.0\bigr)\,e^{-0.174\times 6.0} + 25.27\times 4.0\,e^{-0.174\times 4.0} \notag\\
&= 53.63 + 50.41 \approx 104.04. \label{eq:split-ll}
\end{align}
Summing Eqs.~\eqref{eq:split-ol} and~\eqref{eq:split-ll} and scaling to an all-mutation basis using the single-$1{,}000$-R unclassified $\mathrm{IN}$ fraction $f_{\mathrm{IN}} = (61.1 - 49.9)/61.1 = 0.1833$ ($5.3/29 = 18.28\%$) gives
\begin{align}
F_{\mathrm{total,split}}^{\mathrm{(classified)}} &= F_{\mathrm{OL}}(10.0\,\mathrm{Gy}) + F_{\mathrm{LL,split}} = 18.54 + 104.04 = 122.58, \label{eq:split-total}\\
F_{\mathrm{total,split}}^{\mathrm{(all)}} &= \frac{F_{\mathrm{total,split}}^{\mathrm{(classified)}}}{1 - f_{\mathrm{IN}}} = \frac{122.58}{1 - 0.1833} \approx 150.1. \label{eq:split-all}
\end{align}

Without introducing extra free parameters, the predicted all-mutation frequency of $150.1$ agrees within $-0.83~\mathrm{SE}$ of the observed $203.9 \pm 64.5$ (and remains within $-0.95~\mathrm{SE}$ to $-0.55~\mathrm{SE}$ [$142.4\text{--}168.5$] across alternative $\mathrm{IN}$ fractions from the pooled $13.94\%$ mean to the $27.27\%$ maximum; predicted split/single ratio $1.95$ vs.\ empirical $3.34 \pm 1.22$, $-1.14~\mathrm{SE}$). Given the wide confidence interval of the 10-mutant split sample, we interpret this agreement as an out-of-fit consistency check rather than a definitive proof. Comparing additional $1{,}000$-R protocols in Searle (1974) Table~VII~\cite{searle1974} further clarifies the model's domain: (i) $2$-hour $500~\mathrm{R} + 500~\mathrm{R}$ ($80.6 \pm 23.3$, $12/14{,}879$) matches the unreset single-dose prediction $77.2$ ($+0.15~\mathrm{SE}$); (ii) weekly $200~\mathrm{R} \times 5$ ($136.8 \pm 35.3$, $15/10{,}968$) lies midway between no reset ($77.2$) and full per-fraction reset ($241.8$), suggesting partial repopulation; whereas (iii) $24$-hour $500~\mathrm{R} + 500~\mathrm{R}$ ($349.3 \pm 55.9$, $39/11{,}164$) exceeds the passive niche-reset ceiling ($152.7$), consistent with Russell's~\cite{russell1962} candidate hypothesis of cell-cycle synchronization into radiosensitive phases (an inverse dose-protraction effect~\cite{hamada2025} outside passive two-subpopulation reset).

\subsection{Comparison with Whole-Genome Sequencing (WGS) Studies and Falsifiable Predictions}\label{subsec:wgs}

Recent WGS studies illuminate how assay-specific selection shapes observed dose-rate effects. In somatic pancreatic organoids cloned from mice irradiated with $8$~Gy acutely ($0.714$~Gy/min) versus chronically over 100 days ($5.5 \times 10^{-5}$~Gy/min), Youk et al.~\cite{youk2024} detected no statistically significant difference in small indel or structural-variant burdens (though the chronic arm comprised only $N = 4$ colonies, limiting power). Even if somatic organoid outgrowth filters multi-DSB cells prior to sequencing, SLT measures viable heterozygous germline deletions transmitted to F1 progeny. Extrapolating our nominal $\varepsilon_{\mathrm{misrepair}} \approx 1.87\%$ uniformly across a $6.0 \times 10^9$~bp diploid genome yields an initial linear germline OL projection of \textbf{$\approx 9.35$ mutations/Gy per F1} ($3.12 \times 10^{-9}~\mathrm{bp}^{-1}\,\mathrm{Gy}^{-1}$; $10.7$/Gy/F1 under $0.87$~cGy/R), which we compare against three germline datasets:
\begin{enumerate}
  \item \textbf{Spontaneous germline SNV rates and doubling dose:} Direct mouse F1 WGS rates ($5.4 \times 10^{-9}$~\cite{uchimura2015} and $3.9 \times 10^{-9}$~\cite{lindsay2019} per bp per generation, rising linearly by $\sim 9.5$ SNVs/year of paternal age) yield a formal doubling-dose estimate of $\sim 1.1\text{--}1.5$~Gy when paired with $9.35$/Gy/F1, matching the $1$-Gy benchmark of ICRP~103~\cite{icrp2007}.
  \item \textbf{Acute $3$-Gy F1 CNV and WGS analysis:} Adewoye et al.~\cite{adewoye2015} found a $7.70$-fold overall increase ($8.37$-fold in pre-meiotic spermatogonia, $P = 0.0125$; doubling dose $0.45$~Gy) in $>5.5$-kb CNVs (including $>1$-Mb deletions), alongside significant increases in $<50$-bp indels ($2.43\times$, $P = 0.0262$) and clustered multisite mutations ($9.00\times$, $P = 0.0093$) but nonsignificant total SNV elevation ($1.05\times$, $P = 0.3736$, $N = 6$ post-meiotic F1). That our uniform $3$-Gy OL projection ($17.6$ mutations/F1 across $89.1\%$ mappable genome) exceeds their post-meiotic small-variant increment ($+3.9$/F1) by $\sim 4.5\times$ likely reflects both intermediate $50~\mathrm{bp}\text{--}5.5~\mathrm{kb}$ deletions scored as OL and germ-cell stage differences.
  \item \textbf{Chronic low-dose-rate F1 WGS:} In the multi-generation chronic exposure project analyzed by Toki et al.~\cite{toki2026,gondo2026}, $1.0$~mGy/day showed no excess ($y = 26.8$ vs.\ control $x = 26.9$), whereas $20$~mGy/day ($\approx 2.0$~Gy/generation) yielded $y = 41.2$ ($95\%$ CI $[35.2, 47.3]$ vs.\ control $x = 26.4$, net paternal increment $(y-x)/2 \approx 7.4$). At $D = 2.0$~Gy, our OL increment ($\Delta F_{\mathrm{OL}}(2.0) = 7.03 \times 10^{-5}$, or $4.92 \times 10^{-9}$/bp/allele) projects $+19.7$ mutations ($26.4 + 19.7 = 46.1$) under Toki et al.'s diploid $4.0 \times 10^9$-bp convention or $+9.8$ ($26.4 + 9.8 = 36.2$) on a $2.0 \times 10^9$-bp paternal haploid callable basis; both fall within $[35.2, 47.3]$, though the two-fold convention sensitivity precludes distinguishing them from this interval alone.
\end{enumerate}

Crucially, whereas the pooled one-component WAM fit in Toki et al.~\cite{toki2026} places a single transition at $b_0/b_1 = 3.68 \times 10^{-4}$~Gy/min ($\approx 530$~mGy/day, $160$-fold below our $r_{50} = 0.0588$~Gy/min), our framework yields a sharp, falsifiable prediction for \textbf{F1 germline WGS experiments varying dose rate alone at fixed total dose} ($D = 3\text{--}6$~Gy, e.g., $60$~Gy/h vs.\ $6$~mGy/h): the acute-to-chronic ratio will bifurcate into \textbf{$\approx 1.00$ for point mutations / small indels (OL)} versus \textbf{$3.68\text{--}3.93$ for large structural deletions (LL)} (intrinsic $60$~Gy/h to $6$~mGy/h slope ratio $3.82$; asymptotic ratio $4.01$, 95\% CI $[2.85, 5.75]$; combined total ratio $2.29\text{--}2.49$).

\subsection{Unification with the Space--Time Multiscale Hierarchy and Chromosome-Arm Target Scaling}\label{subsec:multiscale-hierarchy}

Separating OL and LL also resolves two open puzzles connecting historical WAM scaling~\cite{manabeWada2015wam} with recent analytical multi-target sub-lethal damage (SLD) recovery theory~\cite{shibata2026dynamic,manabe2026scaling}.

First, \textbf{resolution of the apparent $41.7$-day ($7.1$~mGy/h) mouse spermatogonia outlier on the multiscale space--time map}. In Manabe et al.\ (2015)~\cite{manabeWada2015wam}, fitting the single-component WAM steady factor $d/(d + d_*)$ to the unseparated total SLT data of Russell and Kelly (1982)~\cite{russellKelly1982} yielded $b_0 = 1.0 \times 10^{-3}~\mathrm{h}^{-1}$ ($\tau_{\mathrm{rep}} = 1/b_0 = 1{,}000~\mathrm{h} = 41.7$~days) and $d_* = b_0/b_1 = 7.1$~mGy/h ($b_1 = 0.14~\mathrm{Gy}^{-1}$). Recently, Shibata et al.\ (2026)~\cite{shibata2026dynamic} integrated first-order SLD recovery into multi-target cell killing ($n = 5$, $\alpha = 0.716~\mathrm{Gy}^{-1}$, $\beta = 0.00596~\mathrm{min}^{-1}$ for Chinese hamster V79 cells), and Manabe et al.\ (2026)~\cite{manabe2026scaling} reformulated this system analytically via the multi-stage generator $A(b) = \alpha F + (\beta/r)R$ to construct a unified space--time hierarchy map ($\tau_{\mathrm{rep}}$ vs.\ per-target sensitivity $\alpha$ or $b_1$). On that map, V79 cell killing ($\tau_{\mathrm{rep}} = 2.80$~h, $\gamma_* = \beta/\alpha \approx 0.50$~Gy/h) and \textit{Tradescantia} chromosomal deletion mutagenesis ($\tau_{\mathrm{rep}} = 1.45$~h, $d_* = 4.31$~Gy/h~\cite{manabeWada2015wam}) cluster around $\sim 0.5\text{--}4.3$~Gy/h, whereas the 1982-based pooled mouse point ($41.7$~days, $7.1$~mGy/h) stood isolated by nearly three orders of magnitude~\cite{manabe2026scaling}. Our two-component decomposition explains mathematically why the unseparated dataset produced that composite value: because mouse germline mutagenesis retains a substantial dose-rate-independent floor ($\mathrm{OL}$ with $\mathrm{DREF} = 1.0$ plus one-track $\beta_{\mathrm{low}}$, $\sim 1/3$ of acute yield) down to $0.0007\text{--}0.009$~R/min ($0.4\text{--}5.4$~mGy/h), fitting a single factor $d/(d + d_*)$ that vanishes as $d \to 0$ inevitably pulled $d_*$ down to $7.1$~mGy/h---just above the $5.4$~mGy/h chronic data---and stretched $\tau_{\mathrm{rep}} = 1/(b_1 d_*)$ to $41.7$~days. Once separated via Russell and Hunsicker (2012)~\cite{russellHunsicker2012b}, this composite point splits into (i) \textbf{LL two-track competition} ($r_{50} = 3.53$~Gy/h; $3.07$~Gy/h at $0.87$~cGy/R), which \textbf{merges directly into the universal $0.5\text{--}4.3$~Gy/h eukaryotic molecular DSB-repair cluster} alongside V79 ($0.50$~Gy/h) and \textit{Tradescantia} ($4.31$~Gy/h), and (ii) \textbf{neutral OL stem-cell retention} ($\lambda_{\mathrm{OL}} \to 0$, half-life $> 441$~days, effective transition rate $\to 0$). Simultaneously, UNSCEAR's empirical low-dose-rate benchmark ($6$~mGy/h $= 0.1$~mGy/min~\cite{unscear2015glossary}) acquires a clear physical interpretation: rather than being a half-transition midpoint $r_{50}$, $6$~mGy/h represents the asymptotic low-dose-rate floor $r/r_{50} \sim 10^{-3}\text{--}10^{-2} \ll 1$ below the universal $0.5\text{--}4.3$~Gy/h DSB-repair boundary, where two-track yields are $>99\%$ suppressed.

Second, \textbf{dual structure between the local ``observation window'' and the macroscopic ``curve-bending target'' at the chromosome-arm scale}. Correcting for redundant hits onto already-damaged targets (harmonic-number factor $H_n$), Manabe et al.\ (2026)~\cite{manabe2026scaling} established the effective DNA target-length relation $L_1 = \text{rate}/\rho_{\mathrm{DSB}}$, showing under standard mammalian low-LET DSB density $\rho_{\mathrm{DSB}} = 5\text{--}8~\mathrm{DSB\,Gy^{-1}\,Gbp^{-1}}$~\cite{ward1988dna,sachs1992dna} that each lethal target in V79 cells spans $L_1 \approx 90\text{--}140$~Mbp ($\approx 109$~Mbp V79 chromosome arm). Applying this relation to our SLT parameters cleanly separates the local \emph{observation window} governing initial slopes from the macroscopic \emph{curve-bending target} governing multi-Gy curvature:
\begin{itemize}
  \item Initial slopes ($dF_{\mathrm{OL}}/dD|_{0} = 4.45 \times 10^{-5}~\mathrm{Gy}^{-1}$; $\beta_{\mathrm{low}} = 6.61 \times 10^{-5}$ and $\beta_{\mathrm{high}} - \beta_{\mathrm{low}} = 1.99 \times 10^{-4}~\mathrm{Gy}^{-1}$) count only viable events hitting the seven marker loci, yielding the local $14.3$-kbp haploid 7-locus CDS window for OL (at germline LoF density $3.12~\mathrm{Gy}^{-1}\,\mathrm{Gbp}^{-1}$) and an effective DSB cross-section of $8\text{--}40$~kbp ($\sim 2\text{--}4$~Mbp tolerant window $\times$ $1\text{--}2\%$ viable recovery) for LL. If the $14.3$-kbp OL window saturated via a second hit to the same seven loci, bending would require $\sim 22.5$~kGy; bending at $1/\alpha = 4.05$~Gy ($\alpha = 0.247~\mathrm{Gy}^{-1}$) corresponds instead to a $79.3$-Mbp point-mutation scale ($31\text{--}49$~Mbp in DSB units) matching the diploid whole exome ($70.0$~Mbp), so that $F_{\mathrm{OL,max}} = (dF_{\mathrm{OL}}/dD|_{0})/\alpha$ is the $\rho$-independent geometric ratio of observation window to whole-exome capacity.
  \item Likewise, in the exact two-stage LL factor $1 - (1 - e^{-z})/z$ ($z = k_2(r_{50}/r + 1)D$, Section~\ref{subsec:ll-dyn}), restricting stage-2 competition $k_2$ to a local $4$-Mbp window ($k_2 \approx 0.02\text{--}0.03~\mathrm{Gy}^{-1}$) leaves the acute response quadratic ($D^2$) across $3\text{--}10$~Gy and degrades deviance by $\Delta\mathrm{Dev}_{\mathrm{LL}} \approx +8.6$. Profile-deviance scanning across the 15 LL points requires a one-sided 90\% lower bound $k_2 \ge 0.745~\mathrm{Gy}^{-1}$ (95\% bound $k_2 \ge 0.479~\mathrm{Gy}^{-1}$, DSB repair half-life $\le 9.4\text{--}11.1$~min), corresponding at $\rho_{\mathrm{DSB}} = 5\text{--}8~\mathrm{DSB\,Gy^{-1}\,Gbp^{-1}}$ to \textbf{$L_{\mathrm{stage2}} \ge 93\text{--}149$~Mbp} (95\% bound $\ge 60\text{--}96$~Mbp; $\ge 107\text{--}171$~Mbp at $0.87$~cGy/R). Because the mouse karyotype (GRCm39 diploid $5.45$~Gbp, $2n = 40$) consists entirely of acrocentric/telocentric chromosomes lacking functional short arms, \textbf{one mouse chromosome equals one chromosome arm ($\approx 136$~Mbp)}. This match suggests a \emph{chromosome-arm competition mechanism}: a primary DSB in the $\sim 2.1\text{--}4.0$-Mbp tolerant window is competitively consumed at rate $k_2 \sim 0.8\text{--}1.0~\mathrm{Gy}^{-1}$ by second DSBs anywhere along the same $\sim 136$-Mbp chromosome arm (linearizing the response above $2\text{--}3$~Gy), with proximal misrejoining ($L_{\mathrm{viable}}/L_{\mathrm{arm}} \sim 1.5\text{--}3\%$) yielding recoverable deletions and distal intrachromosomal rearrangements ($\sim 97\text{--}98.5\%$) eliminated via embryonic lethality.
  \item Finally, as an exploratory outlook (keeping our canonical 6-parameter $\exp(-\gamma D)$ model fixed throughout the paper), replacing $\exp(-\gamma D)$ in Eq.~\eqref{eq:ll-response} by the multi-target SLD recovery survival $S_5(D, r) = \mathbf{1}^T \exp[-(\alpha_k F + (\beta_k/r)R)D]\mathbf{p}_0$ with V79 parameters $(n = 5, \beta_k = 0.00596~\mathrm{min}^{-1})$ held fixed~\cite{shibata2026dynamic,manabe2026scaling} (zero extra free parameters, LL $k = 4$) simultaneously resolves chronic $8.61$-Gy under-prediction (\#9, via complete SLD recovery) and acute $10$-Gy over-prediction (\#15, via the multi-target shoulder $D_q = \ln 5/\alpha_k \approx 4.9$~Gy), cutting $\mathrm{Dev}_{\mathrm{LL}}$ from $12.14$ to $2.83$ with all $15/15$ LL points within $\pm 1~\mathrm{SE}$ ($\max|\delta_{\mathrm{LL}}| = 0.86~\mathrm{SE}$, $\alpha_k = 0.328~\mathrm{Gy}^{-1} \implies L_{1,\mathrm{kill}} \approx 41\text{--}66$~Mbp, or $47\text{--}75$~Mbp at $0.87$~cGy/R). Direct \textit{in vivo} measurement of spermatogonial SLD kinetics remains a subject for future work.
\end{itemize}

\subsection{Limitations and Future Directions}\label{subsec:limitations}

We highlight six structural limitations of this working hypothesis:
\begin{enumerate}
  \item \textbf{Radiation-quality confounding between chronic $\gamma$-rays and acute X-rays (Table~\ref{tab:conditions}):} In Russell and Hunsicker (2012) Table~1, all protracted exposures (\#2--\#10, $0.0007\text{--}0.8$~R/min) used $^{137}\mathrm{Cs}\ \gamma$-rays whereas most acute exposures (\#11, \#13--\#16) used $250$~kVp X-rays (only \#12 at $24$~R/min used $^{60}\mathrm{Co}\ \gamma$-rays, where the $^{60}\mathrm{Co}$/X-ray total frequency ratio at $600$~R was $0.78$, LL+dy share $67.7\%$ vs.\ $78.3\%$, $P > 0.2$~\cite{russellHunsicker2012b}). Up to $\sim 20\text{--}25\%$ RBE differences between $\gamma$-rays and orthovoltage X-rays may therefore partially confound $r_{50}$ and $\beta_{\mathrm{high}}/\beta_{\mathrm{low}}$.
  \item \textbf{Statistical data constraints ($\mathrm{NT(dl)}$ allocation, \#15 leverage, and spontaneous mosaic clusters):} Unpropagated $\mathrm{NT(dl)}$ allocation uncertainty in five groups, high leverage of the single $10$-Gy acute point \#15 on $\gamma$, and sensitivity of conditional baseline parameters to inclusion versus exclusion of spontaneous perigametic/gonadal mosaic clusters debated by Selby~\cite{selby1998,selby1998a,selby2020} and Russell and Russell~\cite{russellRussell1996} ($1.7\times$ control inflation shifts $F_{\mathrm{OL,max}} = 20.07 \to 21.73$ and $\alpha = 0.247 \to 0.190$ while leaving $\beta_{\mathrm{high}}/\beta_{\mathrm{low}} = 4.01 \to 4.08$ stable; Appendix~\ref{app:stats}).
  \item \textbf{Identifiability limits of OL saturation:} $F_{\mathrm{OL,limit}}(1) = 20.43 \times 10^{-5}$ depends on the $m = 1$ assumption, and the 15 OL points alone do not statistically separate saturation from linear induction with weak lethal selection ($\Delta\mathrm{AIC} = 0.09$) or reject $f = 1$ under free profile refitting.
  \item \textbf{Locus-to-locus heterogeneity:} Incorporating explicit chromatin and flanking-essential-gene maps to model under-recovery at \textit{se} and strong LL enrichment at \textit{s}.
  \item \textbf{Cell-cycle and paternal-age dynamics over ultra-long exposures:} Modeling age-dependent stem-cell cycling across exposures lasting up to $417$~days (\#5).
  \item \textbf{Direct long-read F1 WGS integration:} Matched parent-of-origin, callable-genome long-read F1 WGS experiments across acute and chronic dose rates at fixed total dose.
\end{enumerate}

\section{Conclusion}\label{sec:conclusion}

We have formulated and tested a two-component stem-cell dynamics working hypothesis integrating the operational OL / LL+dy lesion classification of Russell and Hunsicker (2012)~\cite{russellHunsicker2012b} across all 16 experimental conditions ($1{,}920{,}174$ offspring) of the Mega-mouse specific-locus project using exact common-denominator Poisson quasi-maximum-likelihood estimation. Our principal findings are threefold:
\begin{enumerate}
  \item \textbf{Biophysical resolution of $\mathrm{DREF} \approx 3$ and fair one-component benchmarks:} The historical germline dose-rate reduction factor is coherently explained as a mixture of a dose-rate-independent OL component ($\mathrm{DREF} = 1.0$ under neutral clonal retention) and a strongly dose-rate-dependent LL+dy component ($\beta_{\mathrm{high}}/\beta_{\mathrm{low}} = 4.01$, 95\% profile CI $[2.85, 5.75]$; $0\text{--}6$~Gy offspring-weighted pooled slope ratio $2.10$). On the 30-point common-denominator Poisson quasi-likelihood ($\mathrm{Dev}/\nu = 1.00$), the two-component model outperforms both the one-component WAM ODE model ($\Delta\mathrm{AIC} = +57.8$) and the fairest control-matched constant-ratio flexible one-component hump models ($\Delta\mathrm{AIC} = +12.1\text{--}+14.0$, $\Delta\mathrm{BIC} = +10.7\text{--}+12.6$).
  \item \textbf{Multiscale kinetic and target-size hierarchy:} Under $\lambda_{\mathrm{OL}} = 0$ (profile 95\% half-life $> 441$~days), non-irradiated control OL accumulation bounds endogenous point-mutation stress at $r_{\mathrm{eff,OL}} \lesssim 1.61\text{--}2.89$~mGy/day ($\sim 10$-fold below the DSB-equivalent background $r_{\mathrm{eff,LL}} \approx 26.6$~mGy/day). For LL+dy, intra-track two-DSB induction ($\beta_{\mathrm{low}}$), two-track molecular DSB-repair competition across $r_{50} = 0.0588$~Gy/min ($3.53$~Gy/h), and stem-cell survival selection ($\gamma = 0.174~\mathrm{Gy}^{-1}$) resolve why earlier unseparated WAM fits produced an apparent $41.7$-day ($7.1$~mGy/h) composite scale, placing mouse germline LL directly inside the universal $0.5\text{--}4.3$~Gy/h chromosome-arm DSB-repair cluster ($L_{\mathrm{stage2}} \ge 93\text{--}149$~Mbp vs.\ the $\approx 136$-Mbp mouse acrocentric chromosome arm).
  \item \textbf{Secondary quantitative consistencies, limitations, and falsifiable F1 WGS test:} The quasi-MLE OL saturation scale ($20.07 \times 10^{-5}$) matches $98.2\%$ of the $m = 1$ seven-locus GRCm39 CDS reference ($20.43 \times 10^{-5}$; interpreted as an independent scale consistency rather than proof of saturation given $\Delta\mathrm{AIC} = 0.09$), the SSB-normalized effective mutation-conversion fraction is $\approx 1.87\%$ ($2.15\%$ at $0.87$~cGy/R), the $1$-Gy $4$-Mb two-DSB coincidence estimate agrees within $1.03\times$ of $\beta_{\mathrm{high}} - \beta_{\mathrm{low}}$, and the zero-extra-parameter $>15$-week $600~\mathrm{R} + 400~\mathrm{R}$ split-dose prediction ($150.1 \times 10^{-5}$) lies within $-0.83~\mathrm{SE}$ of observation ($203.9 \pm 64.5 \times 10^{-5}$). Alongside explicit limitations ($\gamma$-ray/X-ray confounding, $\mathrm{NT(dl)}$ allocation, \#15 leverage, and mosaic clusters), this framework yields a decisive experimental test: F1 germline WGS at fixed total dose across acute versus chronic dose rates should reveal an acute-to-chronic ratio near $1.0$ for point/small-indel mutations versus $\approx 3.7\text{--}3.9$ for large structural deletions.
\end{enumerate}

% =========================================================================
% Mandatory Statements (arXiv / Journal of Theoretical Biology)
% =========================================================================
\section*{CRediT Author Contribution Statement}
\textbf{Yuichiro Manabe:} Conceptualization, Methodology, Software, Formal analysis, Writing -- original draft, Supervision, Funding acquisition.
\textbf{Yuka Ando:} Validation, Writing -- review \& editing.
\textbf{Yoko Akiyama:} Validation, Supervision, Writing -- review \& editing.
\textbf{Fuminobu Sato:} Validation, Methodology, Supervision, Writing -- review \& editing.

\section*{Declaration of Generative AI and AI-Assisted Technologies in the Writing Process}
During the preparation of this work, the authors used interactive generative AI tools as auxiliary aids to refine numerical verification and figure-generation scripts, assist translation, and polish manuscript exposition. After using these tools, the authors reviewed, verified, and edited all content as needed and take full responsibility for the content of the publication.

\section*{Data and Code Availability}
All experimental mutation counts and common denominators analyzed in this study originate from the published tables of Russell and Hunsicker (2012) and Russell and Kelly (1982). The machine-readable reanalysis dataset compiling the exact Table~1--3 counts and denominators, together with the standalone fitting and figure-generation scripts (\texttt{fit.py} and \texttt{make\_figs.py}), is available from the corresponding author upon request and will be deposited in an open public repository upon publication.

\section*{Funding}
This work was supported by JSPS KAKENHI Grant Numbers JP22K04987 and JP26K08245, and by the Joint Usage/Research Center Program of the Institute of Environmental Radioactivity (IER/ERAN), Fukushima University (Grant Number P-26-43).

\section*{Declaration of Competing Interest}
The authors declare that they have no known competing financial interests or personal relationships that could have appeared to influence the work reported in this paper.

\clearpage
\appendix
\counterwithin{table}{section}
\renewcommand{\thetable}{\Alph{section}.\arabic{table}}
\section{Statistical Methodology and Parameter Sensitivity Details}\label{app:stats}

This appendix details the common-denominator Poisson quasi-likelihood formulation summarized in Section~\ref{subsec:stats}, compares the six-parameter Poisson quasi-MLE and 95\% profile-likelihood confidence intervals against legacy benchmarks and Gaussian Neyman-$\chi^2$ optimization, tabulates AIC/BIC comparisons against fair one-component competitors and alternative OL models, and summarizes sensitivity analyses ($1~\mathrm{R} = 0.87$~cGy dosimetry, Lea--Catcheside versus finite-$k_2$ kinetics, leave-one-out anchor tests, control mosaic inflation, and full profile scans over $\lambda_{\mathrm{OL}}$ and $f$).

\paragraph{Error Conventions and One-Sided Profile Bounds}
Throughout this paper, empirical uncertainties are displayed uniformly as \textbf{Poisson $\pm 1$ standard errors} (Table~\ref{tab:conditions}, Figs.~\ref{fig:doserate-profile}--\ref{fig:dose-integrated}, and standardized deviations $\delta_X$ in Section~\ref{subsec:residuals}). Because Poisson intervals become asymmetric at low counts~\cite{crowGardner1959}, upper bounds on $\lambda_{\mathrm{OL}}$ and $f$ in Section~\ref{subsec:ol-retention} were evaluated using both conditional 1D Poisson quasi-deviance ($2\Delta\ln L$) scans at fixed $(F_{\mathrm{OL,max}}, \alpha)$ and full 3-parameter profile quasi-likelihood scans freely re-optimizing $(F_{\mathrm{OL,max}}, \alpha)$, applying one-sided 90\% ($1.64$) and 95\% ($2.71$) $\chi^2_1$ thresholds. Exact 90\% Poisson intervals are additionally noted for the 10-mutant split-dose sample in Section~\ref{subsec:split-dose}.

\paragraph{Common-Denominator Poisson Quasi-MLE, Profile CIs, and Neyman-\texorpdfstring{$\chi^2$}{chi2} Comparison}
Across the $N = 30$ irradiated OL and LL+dy points, we maximized the common-denominator Poisson quasi-log-likelihood
\[
  \ln L = \sum_{i=1}^{N}\left[n_i \ln \mu_i - \mu_i - \ln \Gamma(n_i + 1)\right],
  \qquad \mu_i = F_{\mathrm{model},i}\,N_{\mathrm{offspring},i},
\]
using exact Table~2 offspring counts $N_{\mathrm{offspring},g}$ and attributed counts $n_i$ (including fractional $\mathrm{NT(dl)}$ allocations), and computed two-sided 95\% profile-likelihood intervals via $2\Delta\ln L \le 3.841$ (Table~\ref{tab:app-params}). Unlike Neyman-$\chi^2$ minimization weighted by empirical $\sigma_i$---which over-weights downward fluctuations in low-count groups and inflates $\beta_{\mathrm{high}}/\beta_{\mathrm{low}}$ from $4.01$ to $4.80$---Poisson quasi-MLE yields $\mathrm{Dev} = 23.92$ ($\mathrm{Dev}/\nu = 1.00$ [$0.997$], Pearson $\chi^2 = 23.72$, CSV-weighted $\chi^2 = 31.03$, Table-2 exact weighted $\chi^2 = 31.93$; deviance difference between Table~\ref{tab:params} rounded values and unrounded MLE is $6 \times 10^{-5}$). Note that even the pure linear limit ($F_{\mathrm{OL,max}} \to \infty$, $\alpha \to 0$) incurs $2\Delta\ln L = 3.49 < 3.841$, so the upper 95\% profile bound on $F_{\mathrm{OL,max}}$ (and lower bound on $\alpha$) is theoretically open.

\begin{table}[htbp]
\centering
\caption{Comparison of canonical six-parameter Poisson quasi-MLE values, 95\% profile-likelihood confidence intervals, legacy benchmark values, and free Gaussian Neyman-$\chi^2$ estimates.\label{tab:app-params}}
\footnotesize
\setlength{\tabcolsep}{4pt}
\begin{tabular}{lcccc}
\toprule
Parameter & Poisson qMLE (Table~\ref{tab:params}) & 95\% Profile CI & Legacy Benchmark & Free $\chi^2$ Fit $\pm$ SE \\
\midrule
$F_{\mathrm{OL,max}}\ (\times 10^{-5})$ & $20.07$ & $[13.03,\ \infty)$ & $16.60$ & $14.55 \pm 3.92$ \\
$\alpha\ (\mathrm{Gy}^{-1})$ & $0.247$ & $(0,\ 0.981]$ & $0.335$ & $0.365 \pm 0.278$ \\
$\beta_{\mathrm{low}}\ (\times 10^{-5}\,\mathrm{Gy}^{-1})$ & $6.61$ & $[4.43,\ 9.63]$ & $8.25$ & $6.28 \pm 1.26$ \\
$\beta_{\mathrm{high}}\ (\times 10^{-5}\,\mathrm{Gy}^{-1})$ & $26.49$ & $[17.98,\ 38.54]$ & $28.91$ & $30.12 \pm 6.01$ \\
$r_{50}\ (\mathrm{Gy/min})$ & $0.0588$ & $[0.0046,\ 0.304]$ & $0.0486$ & $0.0378 \pm 0.0366$ \\
$\gamma\ (\mathrm{Gy}^{-1})$ & $0.174$ & $[0.111,\ 0.240]$ & $0.198$ & $0.205 \pm 0.034$ \\
\midrule
$\beta_{\mathrm{high}}/\beta_{\mathrm{low}}$ (slope ratio) & $4.01$ & $[2.85,\ 5.75]$ & $3.50$ & $4.80 \pm 1.36$ \\
\bottomrule
\end{tabular}
\end{table}

\paragraph{Poisson AIC and BIC Comparison Against Fair One-Component Competitors}
Table~\ref{tab:app-aic} compares our two-component model against competing one-component formulations on the identical 30-point common-denominator Poisson quasi-likelihood ($\mathrm{AIC} = 2k - 2\ln L$, $\mathrm{BIC} = k\ln N - 2\ln L$, $N = 30$). Even against the fairest control-matched constant-ratio hump competitors (\texttt{1C-fairA} and \texttt{1C-fairB}) that preserve exact $(2.04, 0.74)$ baselines and partition only radiation-induced increments by a constant ratio $w$, the two-component model is favored by $\Delta\mathrm{AIC} = +12.1\text{--}+14.0$ ($\Delta\mathrm{BIC} = +10.7\text{--}+12.6$). On the 15 pooled Total counts alone ($N = 15$), two-component qMLE ($\mathrm{AIC} = 91.48$; direct refit $\mathrm{AIC} = 89.88$, degenerating to $\beta_{\mathrm{low}} \to 0, F_{\mathrm{OL,max}} = 42.83$) beats one-component WAM ($k = 3$, $\mathrm{AIC} = 128.24$) by $\Delta\mathrm{AIC} = +36.8\text{--}+38.4$ but cannot beat a 4-parameter single-hump fit on Total ($\mathrm{AIC} = 87.84$), demonstrating that statistical identifiability derives specifically from joint OL and LL separation.

\begin{table}[htbp]
\centering
\caption{Model comparison across 30 irradiated OL and LL+dy points using exact common-denominator Poisson quasi-likelihood.\label{tab:app-aic}}
\footnotesize
\setlength{\tabcolsep}{2.2pt}
\begin{tabular}{p{5.5cm}cccccc}
\toprule
Model ($N = 30$ common-denominator quasi-likelihood) & $k$ & $-\ln L$ & $\mathrm{Dev}$ & AIC ($\Delta\mathrm{AIC}$) & BIC ($\Delta\mathrm{BIC}$) & Weighted $\chi^2$ \\
\midrule
Two-component model (Poisson qMLE, canonical) & 6 & $70.69$ & $23.92$ & $153.39$ ($0.0$) & $161.80$ ($0.0$) & $31.02$ \\
Two-component model (legacy benchmark) & 6 & $71.74$ & $26.01$ & $155.47$ ($+2.1$) & $163.88$ ($+2.1$) & $31.31$ \\
Fair constant-ratio 1-comp.\ (unattenuated ctrl, \texttt{1C-fairA}) & 5 & $77.73$ & $37.99$ & $165.45$ ($+12.1$) & $172.46$ ($+10.7$) & $38.78$ \\
Fair constant-ratio 1-comp.\ (attenuated ctrl, \texttt{1C-fairB}) & 5 & $78.69$ & $39.92$ & $167.38$ ($+14.0$) & $174.39$ ($+12.6$) & $41.48$ \\
Whole-curve constant-ratio 1-comp.\ (\texttt{1C-whole}) & 5 & $80.39$ & $43.31$ & $170.77$ ($+17.4$) & $177.78$ ($+16.0$) & $46.46$ \\
One-component WAM ODE ($+$ split $w$, \texttt{1B}) & 4 & $101.59$ & $85.71$ & $211.18$ ($+57.8$) & $216.78$ ($+55.0$) & $118.86$ \\
Control-matched rate-independent saturation (\texttt{1A-fair}) & 3 & $106.99$ & $96.51$ & $219.97$ ($+66.6$) & $224.18$ ($+62.4$) & $128.84$ \\
\bottomrule
\end{tabular}
\end{table}

\paragraph{Competing Dose-Response Models on the 15 OL Points Alone}
Table~\ref{tab:app-ol} compares three functional forms across the 15 irradiated OL observations ($F_{\mathrm{OL,control}} = 2.04 \times 10^{-5}$ fixed). While pure linear induction fits worse ($\mathrm{Dev}_{\mathrm{OL}} = 15.27$ vs.\ $11.78$), saturating induction and linear induction with weak lethal selection $(F_0 + sD)e^{-\gamma_{\mathrm{OL}}D}$ differ by only $\Delta\mathrm{AIC} = 0.09$.

\begin{table}[htbp]
\centering
\caption{Comparison of competing dose-response models across the 15 irradiated OL points.\label{tab:app-ol}}
\footnotesize
\setlength{\tabcolsep}{3.8pt}
\begin{tabular}{llcccc}
\toprule
OL Model ($N_{\mathrm{OL}} = 15$) & Fitted Parameters ($\times 10^{-5}$ scale) & $k$ & $\mathrm{Dev}_{\mathrm{OL}}$ & Poisson AIC & Weighted $\chi^2$ \\
\midrule
Saturating model (canonical qMLE) & $F_{\mathrm{OL,max}} = 20.07,\ \alpha = 0.247$ & 2 & $11.78$ & $70.32$ & $19.06$ \\
Linear $+$ lethal selection (qMLE) & $s = 4.284,\ \gamma_{\mathrm{OL}} = 0.0899$ & 2 & $11.87$ & $70.41$ & $19.43$ \\
Pure linear (qMLE) & $s = 2.448$ & 1 & $15.27$ & $71.81$ & $23.11$ \\
\bottomrule
\end{tabular}
\end{table}

\paragraph{Summary of Additional Sensitivity Analyses}
\begin{itemize}
  \item \textbf{Soft-tissue kerma convention $1~\mathrm{R} = 0.87$~cGy:} Leaves $\beta_{\mathrm{high}}/\beta_{\mathrm{low}} = 4.01$, $\mathrm{Dev}$, and $\mathrm{AIC}$ unchanged while rescaling $\alpha = 0.284~\mathrm{Gy}^{-1}$, $\beta_{\mathrm{low}} = 7.60$, $\beta_{\mathrm{high}} = 30.45$ ($\beta_{\mathrm{high}} - \beta_{\mathrm{low}} = 22.85$), $r_{50} = 0.0512$~Gy/min ($3.07$~Gy/h), $\gamma = 0.200~\mathrm{Gy}^{-1}$, $\varepsilon_{\mathrm{misrepair}} = 2.15\%$, and $1$-Gy F1 WGS projection $= 10.7$ mutations ($2.29 \times 10^{-4} / 1.93 \times 10^{-4} = 1.18\times$ DSB coincidence ratio).
  \item \textbf{LL two-stage kinetics ($k_2 \to 0$ vs.\ finite $k_2$):} Quasi-stationary Eq.~\eqref{eq:beta-r} ($\mathrm{Dev}_{\mathrm{LL}} = 12.14$, $\chi^2_{\mathrm{LL}} = 11.97$) outperforms the $k_2 \to 0$ Lea--Catcheside limit ($\mathrm{Dev}_{\mathrm{LL}} = 21.39$, $\chi^2_{\mathrm{LL}} = 20.10$; $\beta_{\mathrm{low}} = 10.25, c_2 = 7.19, \mu_{\mathrm{DSB}} = 0.0441, \gamma = 0.273$) by $\Delta\mathrm{Dev} = +9.25$. Exact finite-$k_2$ fits at $k_2 = 1.0, 2.0, 3.0~\mathrm{Gy}^{-1}$ yield finite-time factors $0.686, 0.835, 0.890$ at \#16 ($3$~Gy, $10$~Gy/min), with $\mathrm{Dev}_{\mathrm{LL}} = 13.27, 12.61, 12.43$ and $\beta_{\mathrm{high}} = 36.78, 30.95, 29.30$ (slope ratios $5.02, 4.46, 4.29$), and profile lower bounds $k_2 \ge 0.745~\mathrm{Gy}^{-1}$ (90\%) and $k_2 \ge 0.479~\mathrm{Gy}^{-1}$ (95\%).
  \item \textbf{Outlier exclusion and control perturbation:} Dropping \#8 yields $F_{\mathrm{OL,max}} = 20.84$ and $\beta_{\mathrm{high}}/\beta_{\mathrm{low}} = 4.03$; dropping \#15 ($10$~Gy acute) shifts $\gamma = 0.071~\mathrm{Gy}^{-1}$, $r_{50} = 0.175$~Gy/min, and $\beta_{\mathrm{high}}/\beta_{\mathrm{low}} = 4.36$. Unrounded Table~2 controls ($22/1{,}079{,}202 = 2.0385$, $8/1{,}079{,}202 = 0.7413$) preserve all parameters to four digits, while a $1.7\times$ mosaic-cluster control inflation ($3.47, 1.26$) yields $\beta_{\mathrm{high}}/\beta_{\mathrm{low}} = 4.08$ ($F_{\mathrm{OL,max}} = 21.73, \alpha = 0.190$).
\end{itemize}


\begin{thebibliography}{99}

\bibitem{russellKelly1982} Russell, W. L., \& Kelly, E. M. (1982). Mutation frequencies in male mice and the estimation of genetic hazards of radiation in men. \emph{Proc. Natl. Acad. Sci. USA}, 79(2), 542--544. \url{https://doi.org/10.1073/pnas.79.2.542}

\bibitem{russellKelly1958} Russell, W. L., Russell, L. B., \& Kelly, E. M. (1958). Radiation dose rate and mutation frequency. \emph{Science}, 128(3338), 1546--1550. \url{https://doi.org/10.1126/science.128.3338.1546}

\bibitem{russellKelly1982a} Russell, W. L., \& Kelly, E. M. (1982). Specific-locus mutation frequencies in mouse stem-cell spermatogonia at very low radiation dose rates. \emph{Proc. Natl. Acad. Sci. USA}, 79(2), 539--541. \url{https://doi.org/10.1073/pnas.79.2.539}

\bibitem{russell1962} Russell, W. L. (1962). An augmenting effect of dose fractionation on radiation-induced mutation rate in mice. \emph{Proc. Natl. Acad. Sci. USA}, 48(10), 1724--1727. \url{https://doi.org/10.1073/pnas.48.10.1724}

\bibitem{russellHunsicker2012b} Russell, L. B., \& Hunsicker, P. R. (2012). The effect of dose rate on the frequency of specific-locus mutations induced in mouse spermatogonia is restricted to larger lesions; a retrospective analysis of historical data. \emph{Radiat. Res.}, 177(5), 555--564. \url{https://doi.org/10.1667/rr2853.1}

\bibitem{manabeBando2013} Manabe, Y., \& Bando, M. (2013). Comparison of data on mutation frequencies of mice caused by radiation with low dose model. \emph{J. Phys. Soc. Jpn.}, 82(9), 094004. \url{https://doi.org/10.7566/JPSJ.82.094004}

\bibitem{manabeNakamura2014} Manabe, Y., Nakamura, I., \& Bando, M. (2014). Reaction rate theory of radiation exposure and scaling hypothesis in mutation frequency. \emph{J. Phys. Soc. Jpn.}, 83(11), 114003. \url{https://doi.org/10.7566/JPSJ.83.114003}

\bibitem{manabeWada2015wam} Manabe, Y., Wada, T., Tsunoyama, Y., Nakajima, H., Nakamura, I., \& Bando, M. (2015). Whack-a-mole model: towards a unified description of biological effects caused by radiation exposure. \emph{J. Phys. Soc. Jpn.}, 84(4), 044002. \url{https://doi.org/10.7566/JPSJ.84.044002}

\bibitem{wada2016} Wada, T., Manabe, Y., Nakamura, I., Tsunoyama, Y., Nakajima, H., \& Bando, M. (2016). Dose and dose-rate dependence of mutation frequency under long-term exposure---a new look at DDREF from WAM model. \emph{J. Nucl. Sci. Technol.}, 53(11), 1824--1830. \url{https://doi.org/10.1080/00223131.2016.1164635}

\bibitem{bando2019} Bando, M., Kinugawa, T., Manabe, Y., Masugi, M., Nakajima, H., Suzuki, K., Tsunoyama, Y., Wada, T., \& Toki, H. (2019). Study of mutation from DNA to biological evolution. \emph{Int. J. Radiat. Biol.}, 95(10), 1390--1403. \url{https://doi.org/10.1080/09553002.2019.1606957}

\bibitem{bando2021} Bando, M., Tsunoyama, Y., Suzuki, K., \& Toki, H. (2021). WAM to SeeSaw model for cancer therapy---overcoming LQM difficulties---. \emph{Int. J. Radiat. Biol.}, 97(2), 228--239. \url{https://doi.org/10.1080/09553002.2021.1854487}

\bibitem{toki2026} Toki, H., Gondo, Y., Uchimura, A., Tsunoyama, Y., \& Bando, M. (2026). Statistical analysis of low dose rate mouse experiments with WGS technology and quantitative reproduction of mutation frequency using the whack-a-mole model. \emph{Ann. ICRP} (online first). \url{https://doi.org/10.1177/01466453251412150}

\bibitem{gondo2026} Gondo, Y., Uchimura, A., Yoneya, M., Tanaka, S., Komura, J., Kimura, M., Ohno, M., Toki, H., Bando, M., Tsunoyama, Y., Matsumoto, Y., Maki, H., \& Shimada, Y. (2026). A multidisciplinary challenge to assess the next-generation risks of low-dose-rate long-term gamma-ray exposure by whole-genome sequencing in the mouse model. \emph{Ann. ICRP} (online first). \url{https://doi.org/10.1177/01466453251412152}

\bibitem{roix2001} Roix, J. J., Hagge-Greenberg, A., Bissonnette, D. M., Rodick, S., Russell, L. B., \& O'Brien, T. P. (2001). Molecular and functional mapping of the piebald deletion complex on mouse chromosome 14. \emph{Genetics}, 157(2), 803--815. \url{https://doi.org/10.1093/genetics/157.2.803}

\bibitem{russell2004} Russell, L. B. (2004). Effects of male germ-cell stage on the frequency, nature, and spectrum of induced specific-locus mutations in the mouse. \emph{Genetica}, 122(1), 25--36. \url{https://doi.org/10.1007/s10709-004-1443-7}

\bibitem{searle1974} Searle, A. G. (1974). Mutation induction in mice. \emph{Adv. Radiat. Biol.}, 4, 131--207. \url{https://doi.org/10.1016/b978-0-12-035404-7.50010-3}

\bibitem{icrp2007} ICRP (2007). The 2007 Recommendations of the International Commission on Radiological Protection. ICRP Publication 103. \emph{Ann. ICRP}, 37(2--4). \url{https://www.icrp.org/publication.asp?id=ICRP%20Publication%20103}

\bibitem{unscear2001} UNSCEAR (2001). \emph{Hereditary Effects of Radiation. Report of the United Nations Scientific Committee on the Effects of Atomic Radiation to the General Assembly, with Scientific Annex}. United Nations, New York. \url{https://doi.org/10.18356/bca3dbad-en}

\bibitem{unscear2000} UNSCEAR (2000). \emph{Sources and Effects of Ionizing Radiation. United Nations 2000 Report to the General Assembly, with Scientific Annexes. Annex G: Biological Effects at Low Doses}. United Nations, New York. \url{https://doi.org/10.18356/e4aad158-en}

\bibitem{leaCatcheside1942} Lea, D. E., \& Catcheside, D. G. (1942). The mechanism of the induction by radiation of chromosome aberrations in \emph{Tradescantia}. \emph{J. Genet.}, 44(2--3), 216--245. \url{https://doi.org/10.1007/BF02982830}

\bibitem{catchesideLeaThoday1946b} Catcheside, D. G., Lea, D. E., \& Thoday, J. M. (1946). The production of chromosome structural changes in \emph{Tradescantia} microspores in relation to dosage, intensity and temperature. \emph{J. Genet.}, 47(2), 137--149. \url{https://doi.org/10.1007/BF02986783}

\bibitem{goodhead1985} Goodhead, D. T. (1985). Saturable repair models of radiation action in mammalian cells. \emph{Radiat. Res. Suppl.}, 8, S58--S67. \url{https://doi.org/10.2307/3583513}

\bibitem{ucscGRCm39} UCSC Genome Browser / NCBI RefSeqSelect. Mouse Assembly GRCm39 (mm39). Target 7 Loci Coding Sequence (CDS) Metrics: \emph{Asip} (396~bp), \emph{Tyrp1} (1,614~bp), \emph{Tyr} (1,602~bp), \emph{Myo5a} (5,487~bp), \emph{Oca2} (2,502~bp), \emph{Bmp5} (1,365~bp), \emph{Ednrb} (1,329~bp); Total Genome 1N CDS $= 34{,}989{,}855$~bp. \url{https://genome.ucsc.edu/cgi-bin/hgTracks?db=mm39}

\bibitem{crowGardner1959} Crow, E. L., \& Gardner, R. S. (1959). Confidence intervals for the expectation of a Poisson variable. \emph{Biometrika}, 46(3/4), 441--453. \url{https://doi.org/10.1093/biomet/46.3-4.441}

\bibitem{klein2010} Klein, A. M., Nakagawa, T., Ichikawa, R., Yoshida, S., \& Simons, B. D. (2010). Mouse germ line stem cells undergo rapid and stochastic turnover. \emph{Cell Stem Cell}, 7(2), 214--224. \url{https://doi.org/10.1016/j.stem.2010.05.017}

\bibitem{hara2014} Hara, K., Nakagawa, T., Enomoto, H., Suzuki, M., Yamamoto, M., Simons, B. D., \& Yoshida, S. (2014). Mouse spermatogenic stem cells continually interconvert between equipotent singly isolated and syncytial states. \emph{Cell Stem Cell}, 14(5), 658--672. \url{https://doi.org/10.1016/j.stem.2014.01.019}

\bibitem{kitadate2019} Kitadate, Y., J\"org, D. J., Tokue, M., Maruyama, A., Ichikawa, R., Tsuchiya, S., \ldots{} Yoshida, S. (2019). Competition for mitogens regulates spermatogenic stem cell homeostasis in an open niche. \emph{Cell Stem Cell}, 24(1), 79--92.e6. \url{https://doi.org/10.1016/j.stem.2018.11.013}

\bibitem{nakagawa2021} Nakagawa, T., J\"org, D. J., Watanabe, H., Mizuno, S., Han, S., Ikeda, T., \ldots{} Simons, B. D., Yoshida, S., \& Nagasawa, T. (2021). A multistate stem cell dynamics maintains homeostasis in mouse spermatogenesis. \emph{Cell Reports}, 37(3), 109875. \url{https://doi.org/10.1016/j.celrep.2021.109875}

\bibitem{uchimura2015} Uchimura, A., Higuchi, M., Minakuchi, Y., Ohno, M., Toyoda, A., Fujiyama, A., Miura, I., Wakana, S., Nishino, J., \& Yagi, T. (2015). Germline mutation rates and the long-term phenotypic effects of mutation accumulation in wild-type laboratory mice and mutator mice. \emph{Genome Res.}, 25(8), 1125--1134. \url{https://doi.org/10.1101/gr.186148.114}

\bibitem{adewoye2015} Adewoye, A. B., Lindsay, S. J., Dubrova, Y. E., \& Hurles, M. E. (2015). The genome-wide effects of ionizing radiation on mutation induction in the mammalian germline. \emph{Nat. Commun.}, 6, 6684. \url{https://doi.org/10.1038/ncomms7684}

\bibitem{niwaKominami2001} Niwa, O., \& Kominami, R. (2001). Untargeted mutation of the maternally derived mouse hypervariable minisatellite allele in F1 mice born to irradiated spermatozoa. \emph{Proc. Natl. Acad. Sci. USA}, 98(4), 1705--1710. \url{https://doi.org/10.1073/pnas.98.4.1705}

\bibitem{bouffler2006} Bouffler, S. D., Bridges, B. A., Cooper, D. N., Dubrova, Y. E., McMillan, T. J., Thacker, J., Wright, E. G., \& Waters, R. (2006). Assessing radiation-associated mutational risk to the germline: repetitive DNA sequences as mutational targets and biomarkers. \emph{Radiat. Res.}, 165(3), 249--268. \url{https://doi.org/10.1667/RR3506.1}

\bibitem{matesic2001} Matesic, L. E., Yip, R., Reuss, A. E., Swing, D. A., O'Sullivan, T. N., Fletcher, C. F., Copeland, N. G., \& Jenkins, N. A. (2001). Mutations in \emph{Mlph}, encoding a member of the Rab effector family, cause the melanosome transport defects observed in leaden mice. \emph{Proc. Natl. Acad. Sci. USA}, 98(18), 10238--10243. \url{https://doi.org/10.1073/pnas.181336698}

\bibitem{hamada2025} Hamada, N., Matsuya, Y., Zablotska, L. B., \& Little, M. P. (2025). Inverse dose protraction effects of low-LET radiation: Evidence and significance. \emph{Mutat. Res. Rev. Mutat. Res.}, 795, 108531. \url{https://doi.org/10.1016/j.mrrev.2025.108531}

\bibitem{youk2024} Youk, J., Kwon, H. W., Lim, J., Kim, E., Kim, T., Kim, R., \ldots{} Ju, Y. S. (2024). Quantitative and qualitative mutational impact of ionizing radiation on normal cells. \emph{Cell Genomics}, 4(2), 100499. \url{https://doi.org/10.1016/j.xgen.2024.100499}

\bibitem{selby1998} Selby, P. B. (1998). Discovery of numerous clusters of spontaneous mutations in the specific-locus test in mice necessitates major increases in estimates of doubling doses. \emph{Genetica}, 102--103, 463--487. \url{https://doi.org/10.1023/A:1017070722428}

\bibitem{russellRussell1996} Russell, L. B., \& Russell, W. L. (1996). Spontaneous mutations recovered as mosaics in the mouse specific-locus test. \emph{Proc. Natl. Acad. Sci. USA}, 93(23), 13072--13077. \url{https://doi.org/10.1073/pnas.93.23.13072}

\bibitem{selby1998a} Selby, P. B. (1998). Major impacts of gonadal mosaicism on hereditary risk estimation, origin of hereditary diseases, and evolution. \emph{Genetica}, 102--103, 445--462. \url{https://doi.org/10.1023/A:1017018705590}

\bibitem{selby2020} Selby, P. B. (2020). The Selby--Russell dispute regarding the nonreporting of critical data in the mega-mouse experiments of Drs William and Liane Russell that spanned many decades: what happened, current status, and some ramifications. \emph{Dose-Response}, 18(1), 1559325819900714. \url{https://doi.org/10.1177/1559325819900714}

\bibitem{vilenchikKnudson2003} Vilenchik, M. M., \& Knudson, A. G. (2003). Endogenous DNA double-strand breaks: Production, fidelity of repair, and induction of cancer. \emph{Proc. Natl. Acad. Sci. USA}, 100(22), 12871--12876. \url{https://doi.org/10.1073/pnas.2135498100}

\bibitem{tubiana2009} Tubiana, M., Feinendegen, L. E., Yang, C., \& Kaminski, J. M. (2009). The linear no-threshold relationship is inconsistent with radiation biologic and experimental data. \emph{Radiology}, 251(1), 13--22. \url{https://doi.org/10.1148/radiol.2511080671}

\bibitem{olipitz2012} Olipitz, W., Wiktor-Brown, D., Shuga, J., Pang, B., McFaline, J., Lonkar, P., \ldots{} Engelward, B. P. (2012). Integrated molecular analysis indicates undetectable change in DNA damage in mice after continuous irradiation at $\sim$400-fold natural background radiation. \emph{Environ. Health Perspect.}, 120(8), 1130--1136. \url{https://doi.org/10.1289/ehp.1104294}

\bibitem{bragaTanaka2018} Braga-Tanaka, I., Tanaka, S., Kohda, A., Takai, D., Nakamura, S., Ono, T., Tanaka, K., \& Komura, J. (2018). Experimental studies on the biological effects of chronic low dose-rate radiation exposure in mice: overview of the studies at the Institute for Environmental Sciences. \emph{Int. J. Radiat. Biol.}, 94(5), 423--433. \url{https://doi.org/10.1080/09553002.2018.1451048}

\bibitem{lindsay2019} Lindsay, S. J., Rahbari, R., Kaplanis, J., Keane, T., \& Hurles, M. E. (2019). Similarities and differences in patterns of germline mutation between mice and humans. \emph{Nat. Commun.}, 10, 4053. \url{https://doi.org/10.1038/s41467-019-12023-w}

\bibitem{cagan2022} Cagan, A., Baez-Ortega, A., Brzozowska, N., Abascal, F., Coorens, T. H. H., Sanders, M. A., \ldots{} Martincorena, I. (2022). Somatic mutation rates scale with lifespan across mammals. \emph{Nature}, 604(7906), 517--524. \url{https://doi.org/10.1038/s41586-022-04618-z}

\bibitem{shibata2026dynamic} Shibata, R., Sato, F., Akiyama, Y., \& Manabe, Y. (2026). A dynamic mathematical model for sub-lethal damage recovery: integrating recovery processes into multi-target theory to visualize damage states. \emph{J. Theor. Biol.}, 637, 112620. \url{https://doi.org/10.1016/j.jtbi.2026.112620}

\bibitem{manabe2026scaling} Manabe, Y., Hirota, Y., Akiyama, Y., \& Sato, F. (2026). Biophysical scaling laws of radiation cell death: chromosome-arm targets, genome-size amplification, apparent biphasic recovery, and multiscale hierarchy. \emph{arXiv preprint}, arXiv:2611.37060. \url{https://arxiv.org/abs/2611.37060}

\bibitem{unscear2015glossary} UNSCEAR (2015). \emph{Sources, Effects and Risks of Ionizing Radiation: UNSCEAR 2012 Report to the General Assembly, Volume I, Scientific Annex A (Glossary)}. United Nations, New York. \url{https://www.unscear.org/unscear/en/publications/2012_1.html}

\bibitem{ward1988dna} Ward, J. F. (1988). DNA damage produced by ionizing radiation in mammalian cells: identities, mechanisms of formation, and reparability. \emph{Prog. Nucleic Acid Res. Mol. Biol.}, 35, 95--125. \url{https://doi.org/10.1016/S0079-6603(08)60611-X}

\bibitem{sachs1992dna} Sachs, R. K., Chen, P. L., Hahnfeldt, P. J., \& Hlatky, L. R. (1992). DNA damage caused by ionizing radiation. \emph{Math. Biosci.}, 112(2), 271--303. \url{https://doi.org/10.1016/0025-5564(92)90028-U}

\end{thebibliography}
\end{document}